\documentclass[conference]{IEEEtran}
\IEEEoverridecommandlockouts
\usepackage{amsmath,amssymb,amsfonts}
\usepackage{amsthm}
\usepackage{graphicx}
\usepackage{xcolor}
\newif\ifshowrevisions
\showrevisionsfalse
\newcommand{\Rtwo}[1]{{\ifshowrevisions\color{blue}\fi #1}}
\usepackage{cite}
\usepackage{algorithm}      
\usepackage{algorithmic}
\usepackage{array}
\usepackage{hyperref}
\hypersetup{hidelinks}
\usepackage{booktabs}
\usepackage{subcaption}
\usepackage{siunitx}
\usepackage[inline]{enumitem}

\newtheorem{proposition}{Proposition}
\newtheorem{lemma}{Lemma}
\newtheorem{remark}{Remark}
\newtheorem{corollary}{Corollary}

\newcommand{\Rows}{\mathcal R}

\title{AFDM-AirComp for Accurate Wireless Aggregation}

\author{Zeyang~Li, Zeping~Sui,~\IEEEmembership{Member,~IEEE}, and~Carlo~Fischione,~\IEEEmembership{Fellow,~IEEE}
	\thanks{\Rtwo{This work was supported in part by the Swedish Foundation for Strategic Research (SSF) through the Software Artificial Intelligence for Communications (SAICOM) project, in part by the Knut and Alice Wallenberg Foundation (KAW) through the Turning the Air into an AI Computer (TAIRCOMP) project, in part by Digital Futures, and in part by Vinnova (Sweden’s Innovation Agency) through the SYNCRO6G project under Grant~\mbox{2026-01109}.}
		
		Z. Li and C. Fischione are with the School of Electrical Engineering and Computer Science, and the Digital Futures, KTH Royal Institute of Technology, 114 28 Stockholm, Sweden (e-mail: zeyangl, carlofi@kth.se).
		
		Z. Sui is with the School of Computer Science and Electronic Engineering, University of Essex, Colchester CO4 3SQ, U.K. (e-mail: \mbox{zepingsui@outlook.com}).}
}

\AddToHookNext{shipout/foreground}{%
  \put(\dimexpr(\paperwidth-\textwidth)/2\relax,\dimexpr 66bp-\paperheight\relax){%
    \rule{\textwidth}{0.3pt}}%
  \put(\dimexpr(\paperwidth-\textwidth)/2\relax,\dimexpr 55bp-\paperheight\relax){%
    \parbox[t]{\textwidth}{\normalfont\fontsize{8}{9.5}\selectfont
      \textcopyright{} 2026 IEEE. Personal use of this material is permitted.
      Permission from IEEE must be obtained for all other uses, in any current or future media,
      including reprinting/republishing this material for advertising or promotional purposes,
      creating new collective works, for resale or redistribution to servers or lists,
      or reuse of any copyrighted component of this work in other works.}}%
}

\begin{document}
	\maketitle
	
	\begin{abstract}
		\leavevmode {{Over-the-air computation (AirComp) aggregates functions through simultaneous wireless transmissions, but delay-Doppler leakage in doubly selective channels couples the data streams.} {We develop an affine frequency division multiplexing (AFDM)-AirComp transmitter that jointly selects a common chirp parameter and active-column layout for sum estimation. Cyclic index alignment and column-dependent weights establish a common target coefficient for each candidate. Then, the exact channel and full disturbance covariance yield a center-row aggregation-error bound for selecting the best configuration. Moreover, we employ a full-observation linear minimum mean-square error receiver to estimate all sums through a shared covariance factorization. To reduce candidate-evaluation complexity, we design a path-envelope stopping rule that preserves calibration peaks and selection decisions without discarding channel terms. With accurate channel knowledge, matched-criterion ablations demonstrate performance gains from both chirp and layout adaptation. Under the common transceiver design-time protocol, the results show that the proposed joint selection scheme is more accurate than the scalar orthogonal time frequency space (OTFS)-based aggregation counterpart and requires less transceiver design time than the tested matrix OTFS designs that attain comparable or lower MSE, yielding an accuracy versus transceiver design-time tradeoff for calibrated aggregation.}}
		
	\end{abstract}
	
	
	{\section{Introduction}\label{sec:intro}
		Future wireless networks are envisioned to aggregate massive measurement streams and update models from billions of edge devices for federated learning, collaborative sensing, and real-time control~\cite{DCNguyen}. Conventional orthogonal multiple access (OMA) scales poorly in this regime because per-user scheduling, coding, and decoding incur bandwidth, latency, and energy costs that grow with the number of devices. Using the superposition property of the multiple access channel, over-the-air computation (AirComp) aggregates functions in the air~\cite{BNazer}. {Consequently, the data-aggregation phase can serve simultaneously transmitting devices within a common time--frequency block, avoiding separate per-user decoding and making AirComp a compelling primitive for large-scale edge intelligence~\cite{YShao}.}\looseness=-1\par
		
		Local scalars/vectors (e.g., gradients, features) with amplitudes/phases are preprocessed at the AirComp transmitters, yielding joint transmission and the desired function (typically a sum or average) at the fusion center (FC)~\cite{KYang}. Concretely, each device applies a symbol-wise weight to align amplitude (power control) and phase (pre-equalization), so that the received samples approximate the target aggregate after a global scaling at the FC. This paradigm trades exact per-user recovery for direct function recovery, offering substantial gains in throughput and latency~\cite{AŞahin,SWang}. 
		Another line of research studies how over-the-air aggregation supports federated and edge learning at scale~\cite{GZhu,BTegin,XCao}. First, the broadband analog aggregation framework shows that letting multiple devices transmit model updates simultaneously over a wideband multiple-access channel can mitigate communication latency almost linearly with the device population, and it quantifies the received signal-to-noise ratio (SNR) vs.\ truncation and scheduling tradeoffs~\cite{GZhu}. 
		Complementarily, in~\cite{BTegin}, federated learning with over-the-air aggregation via time-varying multi-path channels was analyzed using orthogonal frequency division multiplexing (OFDM) and a server equipped with multiple antennas. Specifically, this paper characterizes Doppler-induced inter-carrier interference (ICI) and derives an upper bound on the convergence rate for federated learning with over-the-air aggregation over time-varying OFDM channels.
		The authors of~\cite{XCao} derive optimization-centric power-control policies for AirComp in fading channels, where a closed-form expression of the threshold rule switches between channel inversion and full-power is derived in static channels, while in time-varying channels, the optimal policy becomes a regularized inversion balancing alignment and noise.
		
		Recent digital AirComp research has focused on enhancing reliability and ensuring compatibility with conventional physical-layer designs. A general framework, namely ChannelComp, employs digital modulation to enable function recovery from superimposed constellations, while the SumComp scheme refines this concept by applying it to pulse amplitude modulation (PAM)/quadrature amplitude modulation (QAM) symbols over the ring of integers, thereby improving estimation accuracy~\cite{SRazavikia,SRazavikia2}. System-level studies have demonstrated OFDM-based broadband digital aggregation with joint channel decoding and aggregation, as well as real-time prototypes for federated edge learning~\cite{LYou}. Digital AirComp has been integrated with unsourced multiple access, vector quantization, and approximate message passing-based recovery for massive access scenarios to efficiently aggregate model updates~\cite{LQiao}. Reliability has further been improved through bit-slicing with maximum a posteriori (MAP) detection, which delineates the SNR regimes where digital AirComp surpasses its analog counterpart~\cite{JLiu}. 
		Moreover, complement-coded digital AirComp has recently been proposed by leveraging two's-complement encoding to map quantized signed values into binary sequences with provably minimal codeword length~\cite{Wang2026ComplementCoded}.
		Additionally, coding-centric advances reveal that repetition-aware channel coding can enhance computation accuracy in digital multiple-access computing~\cite{XYan}.
		
		{To further improve OFDM-based AirComp, the authors in~\cite{YChenOFDM} optimized transmit coefficients and receive filters under individual power constraints using a decoupled-subcarrier model, while frequency-offset-induced ICI was included in scalar transmit/receive optimization in~\cite{EvgenidisICI}.} Nevertheless, the performance of AirComp fundamentally depends on how effectively the waveform and receiver mitigate channel distortion and the resultant interference within the aggregated signal.
		
		In high-mobility scenarios, transmit symbols are spread across the time--frequency (TF) and delay--Doppler (DD) domains by the linear time-varying (LTV) channel, yielding inter-symbol interference (ISI), ICI~\cite{TWang}, and cross-user leakage. Consequently, even with per-device transmit power control, fusion nodes often operate in interference-limited regimes. These issues motivate waveform and receiver designs that exploit the delay--Doppler structure of high-mobility channels.
		
		Orthogonal time–frequency space (OTFS) modulation maps information symbols in the delay–Doppler (DD) domain~\cite{RHadani}. By exploiting quasi-time-invariant DD channels, OTFS spreads each symbol across the entire time–frequency (TF) frame and equalizes in DD, achieving nearly constant effective gains for all symbols. This property makes OTFS attractive in high-Doppler and short-packet scenarios~\cite{ZSui,ZSui2}. 
		To mitigate Doppler while retaining AirComp’s one-shot aggregation, recent works embed AirComp on top of OTFS. Each device modulates symbols in the DD domain, allowing the fusion center (FC) to estimate sums or averages directly from superimposed DD signals, thus combining OTFS’s Doppler resilience with AirComp’s scalability. In~\cite{DZhou}, a robust minimum mean squared error (MMSE) precoder was proposed for OTFS--AirComp under imperfect and outdated CSI, attaining performance gains over conventional solutions. 
		Building on that architecture, the authors in~\cite{DZhou2} studied power allocation between pilot and data symbols alongside robust precoding. By deriving the normalized mean squared error (NMSE) under imperfect channel estimates and solving a total-power-constrained allocation via an interior-point method, they demonstrated NMSE improvements over non-robust precoding and robust precoding without power allocation. More recently, three progressively stronger OTFS--AirComp schemes, namely S1, S2, and S3, have been proposed in~\cite{XHuang} for function estimation over doubly selective multiple-access channels. Specifically, S1 directly estimates the target under noise and interference with joint per-device power control and an FC denoising factor, while S2 inserts zero padding (ZP) to mitigate interference and derives closed-form updates for power, denoising, and a cancellation weight. S2 assumes that all devices share the same Doppler shift, limiting its applicability to heterogeneous mobility. By contrast, S3 exploits OTFS DD-domain characteristics through joint matrix transmit precoding and receive filtering.\looseness=-1\par 
		
		To this end, affine frequency division multiplexing (AFDM) was proposed in~\cite{ABemani} as a backward-compatible alternative to OFDM. AFDM modulates data on chirp subcarriers using the discrete affine Fourier transform (DAFT) parameterized by chirp coefficients, achieving robust BER performance under high mobility \cite{RouAFDM2026}. With a chirp-periodic prefix and suitable parameter selection, the DAFT-domain channel becomes sparse and path-separable, providing full diversity and a low-complexity transceiver structure~\cite{ZSui4,SuiHWI2026}. {Table~\ref{tab:soa_short} summarizes representative design variables and aggregation mechanisms.}\looseness=-1\par
		
		Subsequent studies on AFDM analyzed chirp-parameter optimization under MMSE equalization, deriving BER bounds and practical chirp-parameter selections that yield near-equal-SINR transmission in doubly selective channels, together with iterative low-complexity equalizers~\cite{ZLi}. The GSM--AFDM scheme was developed in~\cite{ZSui3} with several low-complexity detectors and achieved notable SNR gains over OFDM, OTFS, and baseline AFDM in high-Doppler scenarios. Further, the authors in~\cite{GLiu} proposed pre-chirp-domain index modulation (AFDM-PIM), which embeds additional bits via pre-chirp parameter mapping without extra energy, achieves full diversity under ML detection, and optimizes the pre-chirp alphabet to improve BER. Complementarily, Yi et al.~\cite{QYi} studied non-orthogonal AFDM (nAFDM) by introducing a bandwidth-compression factor to overlap chirp subcarriers, improving spectral efficiency while maintaining BER comparable to conventional AFDM. {Adaptive AFDM parameter design also includes block-dependent optimization for power efficiency, interference suppression, and sensing~\cite{YCaoAgile}. More recently, chirp selection and structured channel sparsification have been jointly optimized for low-complexity MMSE detection~\cite{RMaoJoint}, while active-chirp indices can carry additional information through AFDM index modulation~\cite{JZhuIM}. Here, we choose the common layout from calibrated channel statistics to estimate a multi-device sum, with a fixed number of input symbols. The computation exploits the existing path kernel while retaining the channel terms used by the aggregation score and receiver.}\looseness=-1\par
		
		\begin{table*}[t]
			\centering
			{\caption{Representative design mechanisms for over-the-air aggregation.
				}
				\label{tab:soa_short}
				\renewcommand{\arraystretch}{1.12}
				\begin{tabular}{@{}l p{0.2\textwidth} p{0.6\textwidth}@{}}
					\toprule
					\textbf{Work} & \textbf{Signal representation} & \textbf{Aggregation design}\\
					\midrule
					{\cite{XCao,YChenOFDM,EvgenidisICI}} & OFDM & Device coefficients and receive scaling, including an ICI-aware OFDM design.\\
					\midrule
					\cite{DZhou,DZhou2} & OTFS & Robust precoding and pilot/data power allocation with imperfect CSI.\\
					\midrule
					\cite{XHuang} & OTFS & S1 power/scaling design; S2 interference management; S3 matrix transmit/receive optimization.\\
					\midrule
					\cite{SRazavikia2,JLiu,Wang2026ComplementCoded} & Digital mappings & Integer-ring coding, bit-sliced MAP aggregation, and complement-coded modulation.\\
					\midrule
					This work & AFDM & Common chirp/layout selection for sum aggregation; cyclic alignment and column weights; exact structural evaluation and full-covariance combining.\\
					\bottomrule
				\end{tabular}
				
		}\end{table*}

		{Against this backdrop, we propose an AFDM--AirComp scheme for multi-device sum estimation, where a common chirp and active-column layout are jointly selected and device-specific cyclic shifts and weights align the target coefficients. Full-observation LMMSE combining performs aggregation, while a path-envelope stopping rule reduces configuration-search complexity.}
		The main contributions are as follows:
		\begin{itemize}
			{{\item We develop a common chirp and fixed-cardinality transmit-layout selection rule for multi-device sum estimation.} {Cyclic alignment and column weights establish a common target coefficient for each candidate,} {while the corresponding exact channel and disturbance statistics yield a tractable upper bound on full-observation aggregation MSE. We then construct the receiver for the selected configuration.
					\item We derive a path-envelope stopping condition that preserves the calibration peaks and candidate scores while reducing channel evaluation. The stopping proof and data-dependent complexity analysis establish exact structural evaluation of the selection rule, with a full scan in the worst case.
					\item We quantify the tradeoff between accuracy and transceiver design time against fixed configurations and the scalar- and matrix-based OTFS-AirComp schemes of~\cite{XHuang}. We evaluate the individual gains of chirp and layout adaptation and assess design choices by characterizing CSI sensitivity, comparing with alternative receivers, OFDM designs~\cite{YChenOFDM,EvgenidisICI}, and digital mappings.}
		}\end{itemize}
		
		The rest of our paper is organized as follows. Section~\ref{sec:afdm_primer} reviews AFDM and {the guarded path-separation conditions}. 	Section~\ref{sec:model} formulates the AFDM--AirComp system model, and outlines the end-to-end signaling and alignment.
		Section~\ref{sec:band-mrc-blue} presents {covariance-based combining and joint configuration selection, and evaluates their computational costs}. 	Section~\ref{sec:sim} reports simulations and comparisons. Finally, Section~\ref{sec:conclusion} concludes the paper.}

	\noindent{\textit{Notation:} Bold lowercase and uppercase letters denote vectors and matrices, respectively. Superscripts \mbox{$(\cdot)^{\mathsf T}$}, \mbox{$(\cdot)^*$}, \mbox{$(\cdot)^H$}, and \mbox{$(\cdot)^\dagger$} denote transpose, complex conjugate, conjugate transpose, and Moore--Penrose pseudoinverse. The symbols \mbox{$\mathbf0$}, \mbox{$\mathbf1$}, and \mbox{$\mathbf I$} denote the zero vector or matrix, all-ones vector, and identity matrix, with dimensions determined by context. We use \mbox{$\|\cdot\|_2$} for the Euclidean vector norm, \mbox{$\|\cdot\|_{\rm F}$} for the Frobenius norm, \mbox{$\operatorname{tr}(\cdot)$} for the trace, and \mbox{$\mathcal R(\mathbf A)$} for the column space of \mbox{$\mathbf A$}. The operators \mbox{$\mathbb E[\cdot]$} and \mbox{$\operatorname{Cov}(\cdot)$} denote expectation and covariance. Finally, \mbox{$|\mathcal P|$} is set cardinality and \mbox{$(u)_N$} denotes reduction modulo \mbox{$N$}.}
	
	\section{AFDM Fundamentals}
	\label{sec:afdm_primer}
	
	{{AFDM uses the unitary discrete affine Fourier transform (DAFT) to modulate chirp subcarriers~\cite{ABemani}. Throughout this paper, \mbox{$n,p,q\in\{0,\ldots,N-1\}$}, and the unitary DFT has entries \mbox{$[\mathbf F_N]_{p,q}=N^{-1/2}e^{-j2\pi pq/N}$}. }{The chirp matrices are
			\begin{equation}
				\mathbf\Lambda_a(c_a)=\operatorname{diag}\!\left(e^{-j2\pi c_a n^2}\right)_{n=0}^{N-1},
				\quad a\in\{1,2\}.
				\label{eq:chirp_convention}
		\end{equation}}{Thus, we have \mbox{$\boldsymbol\Phi=\mathbf\Lambda_2\mathbf F_N\mathbf\Lambda_1$}, \mbox{$\boldsymbol\Phi^H\boldsymbol\Phi=\mathbf I$}, and the time-domain block is \mbox{$\mathbf s=\boldsymbol\Phi^H\mathbf x$}.} {\Rtwo{Let $\mathbf P_l$ denote the cyclic shift defined by $[\mathbf P_l\mathbf s]_n=s[(n-l)_N]$. The unit cyclic-shift matrix $\mathbf P\triangleq\mathbf P_1$ satisfies $\mathbf P^l=\mathbf P_l$. The receive-time Doppler shift is }\mbox{$\mathbf D(\nu)=\operatorname{diag}\!\left(e^{-j2\pi\nu n/N}\right)_{n=0}^{N-1}$}.}
		{For the \mbox{$i$}th path of a single link, with integer delay \mbox{$l_i$}, normalized Doppler \mbox{$\nu_i=\alpha_i+a_i$}, \mbox{$\alpha_i\in\mathbb Z$}, and \mbox{$a_i\in(-\tfrac12,\tfrac12]$},} {we assume \mbox{$0\le l_i\le l_{\max}\le L_{\rm cp}<N$}. To alleviate ISI, a chirp-periodic prefix (CPP) of length \mbox{$L_{\rm cp}$} is appended to the data block. The time-domain and DAFT-domain sub-channel matrices can be formulated as
			\begin{equation}
				\mathbf T_i=\boldsymbol\Gamma_{{\rm CPP},i}\mathbf D(\nu_i)\mathbf P^{l_i},
				\qquad \mathbf H_i^{\rm D}=\boldsymbol\Phi\mathbf T_i\boldsymbol\Phi^H,
				\label{eq:path_operator}
			\end{equation}
			where the diagonal CPP matrix is specified in~\eqref{eq:cpp_phase}. A single link with \mbox{$P$} paths has the following time-domain and DAFT-domain input-output relationships, respectively:
			\begin{equation}
				\mathbf r=\sum_{i=1}^{P}h_i\mathbf T_i\mathbf s+\mathbf z,\quad \mathbf y=\sum_{i=1}^{P}h_i\mathbf H_i^{\rm D}\mathbf x+\tilde{\mathbf z},
				\label{eq:single_link_io}
		\end{equation}}
		{where \mbox{$\mathbf z\sim\mathcal{CN}(\mathbf0,N_0\mathbf I)$} and \mbox{$\tilde{\mathbf z}=\boldsymbol\Phi\mathbf z$} has the same covariance.}
		
		{On the grid \mbox{$M_1=2Nc_1\in\mathbb Z$}, an input column \mbox{$q$} contributes to one row under integer Doppler, i.e.,} \mbox{{$p=(q-\mathrm{loc}_i)_N$}}{, where} \mbox{{$\mathrm{loc}_i=(\alpha_i+M_1l_i)_N$}}{. Under fractional Doppler, the energy of each column \mbox{$q$} of the \mbox{$i$}th path channel is concentrated near row \mbox{$(q-\mathrm{loc}_i)_N$}~\cite{ABemani}, while the nominal half-width \mbox{$k_\nu$} defines the guard-design neighborhood.
			In the multi-device model, the additional index \mbox{$k$} identifies the device: \mbox{$\mathrm{loc}_{k,i}$} is the shift \mbox{$\mathrm{loc}_i$} of its \mbox{$i$}th path. Let \mbox{$|\alpha_{k,i}|\le\alpha_{\max}$} and \mbox{$0\le l_{k,i}\le l_{\max}$}. Distinct paths of the same device are assumed to satisfy \mbox{$|l_{k,i}-l_{k,j}|\ge D_{\min}$} for \mbox{$i\ne j$}; delays of different devices may coincide. A sufficient local separation condition for these retained path neighborhoods is}
		\begin{equation}
			2Nc_1D_{\min}\ge 2\alpha_{\max}+2\xi_\nu+1,
			\label{eq:sep-cond}
		\end{equation}
		{where \mbox{$\xi_\nu=k_\nu$} is the nominal guard in the chirp design. The fixed configuration uses the odd integer grid defined by}
		\begin{equation}
			\begin{aligned}
				M_{\rm req}&=\left\lceil\frac{2(\alpha_{\max}+\xi_\nu)+1}{D_{\min}}\right\rceil,\\
				M_1&\triangleq\min\{m\in\{1,3,5,\ldots\}:m\ge M_{\rm req}\},
			\end{aligned}
			\label{eq:c1-choice}
		\end{equation}
		{with \mbox{$c_1=M_1/(2N)$} and \mbox{$c_2=1/(2N)$}.} {A sufficient global no-wrap condition for the selected \mbox{$M_1$} is
			\begin{equation}
				M_1l_{\max}+2(\alpha_{\max}+\xi_\nu)<N.
				\label{eq:no-wrap-cond}
			\end{equation}
			The unwrapped retained neighborhoods span an interval of width at most the left-hand side of~\eqref{eq:no-wrap-cond}. Together, conditions~\eqref{eq:sep-cond} and~\eqref{eq:no-wrap-cond} ensure that these neighborhoods remain disjoint modulo \mbox{$N$} for paths of the same device.
			For example, \mbox{$\alpha_{\max}=3$}, \mbox{$\xi_\nu=2$}, \mbox{$D_{\min}=1$}, and \mbox{$l_{\max}=10$} give \mbox{$M_1=11$} and satisfy~\eqref{eq:no-wrap-cond} at \mbox{$N=128$}, since \mbox{$120<128$}.}}
	\begin{figure*}[!t]
		\centering
		\begingroup
		\setlength{\unitlength}{1bp}%
		\resizebox{0.80\linewidth}{!}{%
			\begin{picture}(922.8,225.6)
				\put(0,0){\includegraphics[width=922.8bp]{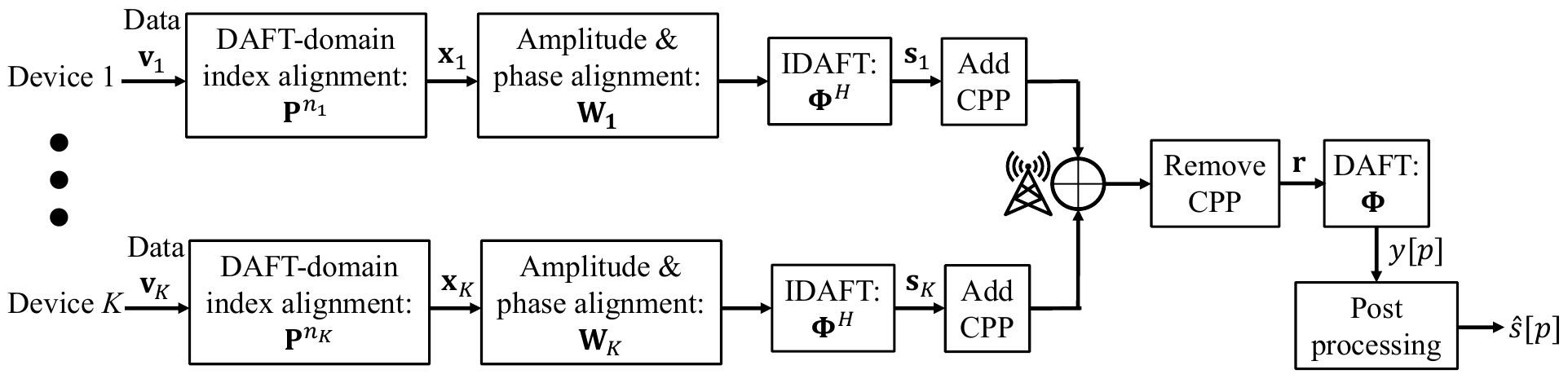}}
				\put(332,146.5){\color{white}\rule{40bp}{21bp}}
				\put(334,12.5){\color{white}\rule{41bp}{21bp}}
				\put(351.6,151.6){\makebox[0pt][c]{\scalebox{1.72}{\Rtwo{$\widetilde{\mathbf W}_1$}}}}
				\put(354.3,17.8){\makebox[0pt][c]{\scalebox{1.72}{\Rtwo{$\widetilde{\mathbf W}_K$}}}}
			\end{picture}%
		}%
		\endgroup
		\caption{{{AFDM-AirComp signaling.} {The weight blocks following \mbox{$\mathbf P^{n_k}$} are \mbox{$\widetilde{\mathbf W}_k=\mathbf P^{n_k}\mathbf W_k\mathbf P^{-n_k}$}, as defined in~\eqref{eq:shifted_weights}.}}
		}
		\label{System}
		\vspace{-1em}
	\end{figure*}
	\section{AFDM-AirComp System Model}\label{sec:model}
	As shown in Fig.~\ref{System}, we consider K devices, where device \mbox{$k \in \{1, \ldots, K\}$} intends to upload
	an \mbox{$N$}-dimensional measurement vector in the DAFT domain, yielding
	{$\mathbf v_k= \bigl[\,v_{k} [0],\ldots,v_{k} [N-1]\bigr]^{\!\mathsf T}\in\mathbb C^{N\times1}$. Inactive entries satisfy \mbox{$v_k[p]=0$} outside \mbox{$\mathcal P$}, while active entries have unit second moments for the weights below.
		\looseness=-1\par}
	
	\subsection{Channel Model}
	{{Device \mbox{$k$} has its own \mbox{$P_k$} paths with gains \mbox{$h_{k,i}$}, integer delays \mbox{$l_{k,i}$}, and normalized Dopplers \mbox{$\nu_{k,i}$}, with \mbox{$i=1,\ldots,P_k$} indexing the paths. Denote its transmitted block by \mbox{$s_k[n]$}, whose prefix extension is
			\begin{equation}
				\bar s_k[t]=
				\begin{cases}
					s_k[t],&0\le t<N,\\
					s_k[N+t]e^{-j2\pi c_1(N^2+2Nt)},&-L_{\rm cp}\le t<0.
				\end{cases}
				\label{eq:cpp_extension}
			\end{equation}
			After CPP removal, the received signal can be formulated as
			\begin{equation}
				r[n]=\sum_{k=1}^{K}\sum_{l=0}^{l_{\max}}g_{k,n}[l]\bar s_k[n-l]+z[n],
				\label{eq:multiuser_samples}
			\end{equation}
			where} {\mbox{$z[n]\sim\mathcal{CN}(0,N_0)$}} {and the per-device channel impulse response can be expressed as
			\begin{equation}
				g_{k,n}[l]=\sum_{i=1}^{P_k}h_{k,i}e^{-j2\pi\nu_{k,i}n/N}\delta[l-l_{k,i}].
				\label{eq:per_user_impulse}
	\end{equation}}}
	
	\subsection{Pilot-aided calibration and weight design}
	\label{sec:calib}
	
	{{Let \mbox{$\mathcal P\subseteq\{0,\ldots,N-1\}$} be the active DAFT-column set.} {During calibration, device \mbox{$k$} sends unit probes on these columns while the other devices are silent or use separable pilot resources. The resulting pilot observations are used to estimate the path parameters and construct the corresponding unweighted DAFT-domain channel, while estimation inaccuracies are modeled by the CSI perturbations in Section~\ref{subsec:ce_model}.}}
	From the measured effective channel coefficients
	\mbox{$H_k^{\mathrm{eff}}(p,q;0)$} which will be defined in~\eqref{eq:def_Heff_general}, the estimated dominant arrival row \mbox{$p_k^\star(q)$} for each probed subcarrier \mbox{$q$} and the per-device frame shift \mbox{$n_k$} can be respectively expressed as
	\begin{align}
		p_k^\star(q)
		&\triangleq
		\arg\max_{p\in\{0,\ldots,N-1\}}
		\bigl|H_k^{\mathrm{eff}}(p,q;0)\bigr|,\\
		n_k
		&\triangleq
		\operatorname*{mode}_{\,q\in\mathcal P} S_k(q).
		\label{eq:def_nk_mode}
	\end{align}
	where \mbox{$S_k(q) \triangleq \bigl(q-p_k^\star(q)\bigr)_N$}. 
	Given the AFDM chirp rate \mbox{$c_1$}, the \mbox{$i$}th path of device \mbox{$k$} with integer Doppler \mbox{$\alpha_{k,i}$} and delay \mbox{$l_{k,i}$} induces an affine row shift
	\mbox{$
		\mathrm{loc}_{k,i} \triangleq \bigl(\alpha_{k,i} + 2N c_1\, l_{k,i}\bigr)_N .
		$}
	Hence, the proposed alignment is anchored to the dominant effective row structure inferred from the pilot-aided effective channel. Under well-separated paths, when one component dominates the effective response, this dominant row can be approximated by a path-induced affine shift. In that case, if
	\mbox{$
		i_k^\star \triangleq \arg\max_{1\le i\le P_k}|h_{k,i}|,
		$}
	then one may approximately write
	\mbox{$
		p_k^\star(q)\approx (q-\mathrm{loc}_{k,i_k^\star})_N,
		\
		n_k \approx \mathrm{loc}_{k,i_k^\star}.
		$}
	{Guard design and covariance-based combining handle non-dominant paths at other rows.\looseness=-1\par}

	{\begin{remark}
			Along the \mbox{$i$}th path of device \mbox{$k$}, the original data column \mbox{$q$} has nominal arrival row after the positive input shift:
			\mbox{$p=(q+n_k-\mathrm{loc}_{k,i})_N$}.
			For an isolated integer-Doppler path, \mbox{$n_k=\mathrm{loc}_{k,i}$} places its contribution at row \mbox{$p=q$}. Under fractional Doppler, the pilot-aided calibration estimates the dominant response, while other paths retain their shifted locations.
			
	\end{remark}}
	Based on the column shift \mbox{$n_k$}, we then denote worst-case diagonal gain as
	\mbox{$
		h_{\min}=\min\limits_{k,\;p\in\mathcal P}\bigl|H_k^{\mathrm{eff}}(p;n_k)\bigr|
		$}
	where \mbox{$H_k^{\mathrm{eff}}(p;n_k)\!=\!H_k^{\mathrm{eff}}(p,p;n_k)$} for \mbox{$p\in\mathcal P$}, and we have a reference aggregate gain as
	\begin{equation}
		\label{eq:def_ctgt}
		{c_{\mathrm{tgt}} \;\triangleq\; \sqrt{\frac{{E_{\max}}}{M}}\,h_{\min}.}
	\end{equation}
	{{where \mbox{$M\!=\!|\mathcal P|$}} {and \mbox{$E_{\max}$} is the per-device useful-block energy budget. With general known symbol variances, the transmit-power constraint is \mbox{$\sum_{q\in\mathcal P}\sigma_{kq}^2|w_k[q]|^2\le E_{\max}$}.}}
	For \mbox{$h_{\min}>0$}, each active column is scaled independently to equalize the diagonal, yielding
	\begin{equation}
		\label{eq:wkp_diag}
		w_k[p]=
		\begin{cases}
			\displaystyle
			{\sqrt{\frac{E_{\max}}{M}}\,}
			\dfrac{h_{\min}\,H_k^{\mathrm{eff}}(p;n_k)^{*}}
			{|H_k^{\mathrm{eff}}(p;n_k)|^{2}}, & p\in\mathcal P,\\[8pt]
			0, & p\notin\mathcal P.
		\end{cases}
	\end{equation}
	{These weights satisfy \mbox{$|w_k[p]|\le\sqrt{E_{\max}/M}$}. If \mbox{$h_{\min}=0$}, we set all transmit weights to zero and use the zero-mean prior estimate.} Consequently, the ideal diagonal component is given by
	\mbox{$
		y^{\mathrm{ideal}}_{\mathrm{diag}}[p]
		\;\triangleq\;
		c_{\mathrm{tgt}}\sum_{k=1}^{K}\,v_k[p].
		$}
	Finally, the diagonal weight matrix can be attained as
	\begin{equation}
		\label{eq:def_Wk}
		\mathbf W_k \triangleq \mathrm{diag}\bigl(w_k[0],\ldots,w_k[N-1]\bigr),
	\end{equation}
	{where \mbox{$w_k[q]=0$} for \mbox{$q\notin\mathcal P$}.}

	\subsection{Modulation}
	{{Given \mbox{$n_k$} from Section~\ref{sec:calib}, define the shifted data \mbox{$\mathbf x_k=\mathbf P^{n_k}\mathbf v_k$}.} {The diagonal weight matrix after the shift is derived as
			\begin{equation}
				\widetilde{\mathbf W}_k=\mathbf P^{n_k}\mathbf W_k\mathbf P^{-n_k},
				\qquad \widetilde w_k[(q+n_k)_N]=w_k[q].
				\label{eq:shifted_weights}
			\end{equation}
			Let \mbox{$\mathcal F$} denote the channel realization and data-independent calibration and receiver information that fixes the shifts, weights, and observation sets. The transmitted block is
			\begin{equation}
				\mathbf s_k=\boldsymbol\Phi^H\widetilde{\mathbf W}_k\mathbf x_k
				=\boldsymbol\Phi^H\mathbf P^{n_k}\mathbf W_k\mathbf v_k.
				\label{eq:sk_weighted}
			\end{equation}
			Since the permutation and IDAFT are unitary, the weight bound and unit-second-moment symbols give \mbox{$\mathbb E[\|\mathbf s_k\|^2\mid\mathcal F]\le E_{\max}$}. A CPP is appended according to~\eqref{eq:cpp_extension}.}}
	
	\subsection{Demodulation}
	{{The receiver estimates the desired column sums directly from the superposition of the devices' individually weighted and shifted waveforms.} {Following~\eqref{eq:path_operator}, we have
			\mbox{$\mathbf T_{k,i}=\boldsymbol\Gamma_{{\rm CPP},k,i} \mathbf D(\nu_{k,i})\mathbf P^{l_{k,i}}$}, with the diagonal CPP matrix \mbox{$\boldsymbol\Gamma_{{\rm CPP},k,i}=\operatorname{diag}(\gamma_{k,i}[n])$} and
			\begin{equation}
				\gamma_{k,i}[n]=
				\exp\!\left\{j2\pi c_1\left[(n-l_{k,i})^2-
				\bigl((n-l_{k,i})_N\bigr)^2\right]\right\}.
				\label{eq:cpp_phase}
			\end{equation}
			This factor is identically one for even \mbox{$N$} and integer \mbox{$2Nc_1$}~\cite{ABemani}. Define \mbox{$\mathbf r_{k,i}=\mathbf T_{k,i}\mathbf s_k$}. The path contributions and received block can be respectively given by
			\begin{equation}
				\begin{aligned}
					\relax[\mathbf r_{k,i}]_n
					&=\gamma_{k,i}[n]e^{-j2\pi\nu_{k,i}n/N}
					s_k[(n-l_{k,i})_N],\\
					\mathbf r&=\sum_{k=1}^{K}\sum_{i=1}^{P_k}h_{k,i}\mathbf r_{k,i}+\mathbf z.
				\end{aligned}
				\label{eq:path_time_domain}
			\end{equation}
			After DAFT, let \mbox{$\mathbf H_{k,i}^{\rm D}=\boldsymbol\Phi\mathbf T_{k,i}\boldsymbol\Phi^H$}. The received signal is
			\[
			\mathbf y=\sum_{k=1}^{K}\sum_{i=1}^{P_k}h_{k,i}\mathbf H_{k,i}^{\rm D}
			\mathbf P^{n_k}\mathbf W_k\mathbf v_k+\tilde{\mathbf z},
			\]}{where \mbox{$\tilde{\mathbf z}\sim\mathcal{CN}(\mathbf0,N_0\mathbf I)$}.} {Define the normalized Dirichlet kernel
			\mbox{$\mathcal D_N(u)=\frac1N\sum_{n=0}^{N-1}e^{j2\pi un/N}$}. Substitution into the path response then gives
			\begin{equation}
				\begin{aligned}
					\relax[\mathbf H_{k,i}^{\rm D}]_{p,q}
					&=e^{j2\pi\left[c_1l_{k,i}^2+c_2(q^2-p^2)-ql_{k,i}/N\right]}\\
					&\quad\times\mathcal D_N(q-p-\nu_{k,i}-2Nc_1l_{k,i}).
				\end{aligned}
				\label{eq:exact_path_kernel}
			\end{equation}
			This expression includes all fractional-Doppler sidelobes. When \mbox{$\nu_{k,i}$} and \mbox{$2Nc_1$} are integers, it yields exactly the integer-path location in Section~\ref{sec:afdm_primer}; a positive input shift replaces the input column by \mbox{$q_k=(q+n_k)_N$}, including in the phase term.
			The per-device aggregate DAFT-domain channel is
			\begin{equation}
				\mathbf H_k^{\rm D}=\sum_{i=1}^{P_k}h_{k,i}\mathbf H_{k,i}^{\rm D}
				=\sum_{i=1}^{P_k}h_{k,i}\boldsymbol\Phi\mathbf T_{k,i}\boldsymbol\Phi^H.
				\label{eq:def_Hk_matrix}
			\end{equation}
			Let \mbox{$\mathbf e_p$} and \mbox{$\mathbf e_q$} be canonical basis vectors and define
			\begin{equation}
				H_k^{\rm eff}(p,q;n_k)\!\triangleq\!\mathbf e_p^H\mathbf H_k^{\rm D}\mathbf P^{n_k}\mathbf e_q\!=\!\sum_{i=1}^{P_k}h_{k,i}G_{k,i}(p,q;n_k),
				\label{eq:def_Heff_general}
			\end{equation}
			where $G_{k,i}(p,q;n_k)=[\mathbf H_{k,i}^{\rm D}]_{p,(q+n_k)_N}$. Using $\mathbf H_k^{\rm eff}(n_k)=\mathbf H_k^{\rm D}\mathbf P^{n_k}$, we obtain
			\begin{equation}
				\mathbf y=\sum_{k=1}^{K}\mathbf H_k^{\rm eff}(n_k)\mathbf W_k\mathbf v_k+\tilde{\mathbf z}.
				\label{eq:consistent_weighted_mac}
		\end{equation}}
		{The observation at row \mbox{$p$} is}}
	\begin{equation}
		\label{eq:yp_split_general}
		\begin{aligned}
			y[p] & \;=\;\sum_{k=1}^{K}\sum_{q=0}^{N-1}
			\,w_k[q]\;H_k^{\mathrm{eff}}(p,q;n_k)\;v_k[q]\;+\;\tilde z[p] \\& \;=\; D[p] \;+\; i_p[p] \;+\; \tilde z[p],
		\end{aligned}
	\end{equation}
	where the desired term \mbox{$D[p]$} and the inter-column interference \mbox{$i_p[p]$} are respectively given by
	{\begin{gather}
			\label{eq:Dp}
			D[p] \;\triangleq\; \sum_{k=1}^{K} \, w_k[p]\; H_k^{\mathrm{eff}}(p,p;n_k)\; v_k[p],\\
			\label{eq:Ip}
			i_p[p] \;\triangleq\; \sum_{k=1}^{K}\sum_{\substack{q=0\\ q\neq p}}^{N-1}
			\, w_k[q]\; H_k^{\mathrm{eff}}(p,q;n_k)\; v_k[q].
	\end{gather}}
	
	Finally, upon estimating each active subcarrier/column \mbox{$p\in\mathcal P$}, the ideal aggregate can be obtained as
	\mbox{$
		s[p] \;\triangleq\; \sum_{k=1}^{K}\,v_k[p].
		$}
	The single–row estimator is given by
	\mbox{$
		\widehat{s}_{\rm single}[p] \;=\; {y[p]}/{c_{\rm tgt}}.
		$}
	We evaluate the reconstruction quality in terms of the MSE between the estimated aggregate \mbox{\(\,\widehat{s}[p]\)} and the ground truth \mbox{\(s[p]\)}. The MSE over a set of evaluated indices \mbox{\(\mathcal P\)} is
	\mbox{$
		\mathrm{MSE} = \frac{1}{K^2 |\mathcal P|}\sum_{p\in \mathcal P} \left|{\widehat{s}[p]-s[p]}\right|^{\!2}.
		$}
	Here, the factor \mbox{\(1/K^2\)} normalizes the error by the square of the number of devices, since \mbox{\(s[p]=\sum_{k=1}^{K} v_k[p]\)} scales linearly with \mbox{\(K\)}.
	
	{An integer timing offset \mbox{$\tau_k$} is incorporated through the effective delay \mbox{$\ell_{k,i}=l_{k,i}+\tau_k$}. With a receive-window reference satisfying \mbox{$0\le\ell_{k,i}\le L_{\rm cp}$} for every path, the circular-channel model applies using \mbox{$\ell_{k,i}$} in the CPP phase, calibration, and guard design.}

	{\section{Linear Estimation of Column Sums}
		\label{sec:band-mrc-blue}}
	
	{{The receiver estimates \mbox{$s[p]=\mathbf1^H\mathbf v[p]$} from DAFT-domain observations. Per-device alignment places the desired contributions nominally around row \mbox{$r=p$}. }{The main receiver uses the complete received block and shares one covariance factorization across all active-column sums. Fixed local receivers provide comparisons under the same transmit weights.}}

	\begin{figure}[t]
		\centering
		{\includegraphics[width = 0.70\linewidth]{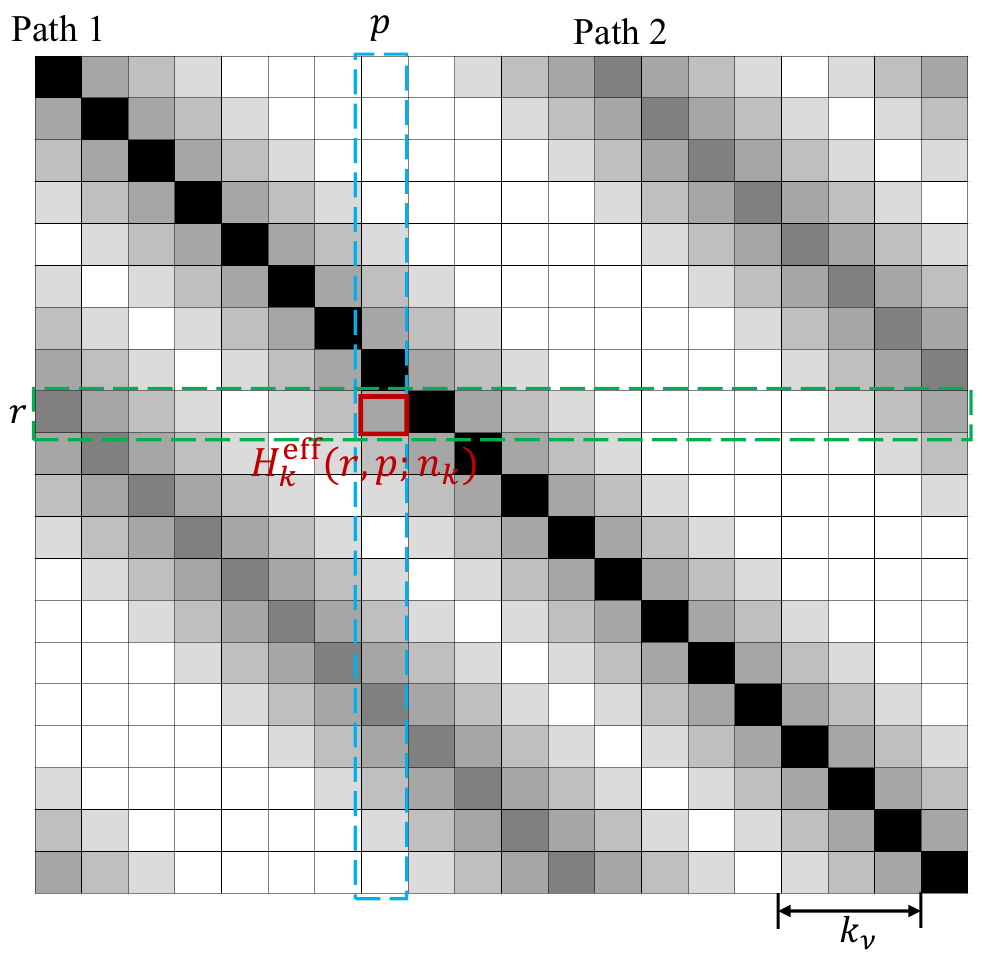}}
		\caption{{{Schematic of the effective-channel indexing under fractional Doppler.} {Shading indicates the nominal concentration of path responses; fractional-Doppler sidelobes extend beyond the shaded region.}}
		}
		\label{H_eff}
	\end{figure}
	
	{\subsection{{Observation sets}}
		{Let \mbox{$\Rows=\{0,1,\ldots,N-1\}$} be all receive rows, and let \mbox{$\mathcal B_p\subseteq\Rows$} denote the selected observation set with cardinality \mbox{$L_p=|\mathcal B_p|$}. Full-observation processing uses \mbox{$\mathcal B_p=\Rows$} and \mbox{$L_p=N$} for every active column. To define a fixed local comparison, order rows \mbox{$r_{p,t}$} by increasing circular distance \mbox{$d_N(r,p)=\min(|r-p|,N-|r-p|)$}, and set
			\begin{equation}
				\mathcal B_p=\{r_{p,t}:t=1,\ldots,L_p\},\quad L_p=\min(K,N).
				\label{eq:def_band_selection}
			\end{equation}
			Both observation sets contain the center row \mbox{$p$} shown in Fig.~\ref{H_eff}. An unbiased sum estimate is feasible under the condition in \textbf{Lemma~\ref{lem:blue-setup}}.}
		
		\subsection{{Observation model, covariance, and whitening}} \label{Banded model}
		{We emphasize that expectations and covariances in the estimator analysis and proofs are conditional on \mbox{$\mathcal F$}, defined in Section~III-C, unless stated otherwise. The transmitted symbols are independent across devices and active columns, independent of \mbox{$\mathcal F$}, and have finite moments satisfying \mbox{$\mathbb E[v_k[q]]=0$} and \mbox{$\mathbb E[|v_k[q]|^2]=\sigma_{kq}^2$}.
			The receiver noise is zero-mean, independent of all transmitted symbols, and has covariance \mbox{$N_0\mathbf I$}, with \mbox{$N_0>0$}.

			Restricting the received vector to \mbox{$\mathcal B_p$} gives}
		\begin{equation}
			\mathbf y_p=\mathbf H_p\mathbf v[p]+\mathbf i_p+\tilde{\mathbf z}_p,
			\qquad \mathbf y_p\in\mathbb C^{L_p},
			\label{eq:def_band_fingerprints}
		\end{equation}
		{where \mbox{$\mathbf v[p]=[v_1[p],\ldots,v_K[p]]^{\mathsf T}$} and \mbox{$\mathbf H_p=[\mathbf h_{1,p},\ldots,\mathbf h_{K,p}]$}.} {For any active column \mbox{$q$}, define
			\begin{equation}
				\begin{aligned}
					\mathbf H_k(\mathcal B_p,q;n_k)
					&= [H_k^{\rm eff}(r,q;n_k)]_{r\in\mathcal B_p},\\
					\mathbf a_{kq}&=w_k[q]\mathbf H_k(\mathcal B_p,q;n_k),
					\qquad \mathbf h_{k,p}=\mathbf a_{kp}.
				\end{aligned}
				\label{eq:def_Hk_band}
		\end{equation}}{Thus \mbox{$\mathbf i_p=\sum_{k=1}^K\sum_{q\in\mathcal P\setminus\{p\}}\mathbf a_{kq}v_k[q]$}.} {Equivalently, let \mbox{$\boldsymbol\chi_p$} stack these interfering symbols and let \mbox{$\mathbf J_p$} contain their coefficient vectors, so that \mbox{$\mathbf i_p=\mathbf J_p\boldsymbol\chi_p$}. The disturbance \mbox{$\mathbf n_p=\mathbf i_p+\tilde{\mathbf z}_p$} has full covariance
			\begin{equation}
				\begin{aligned}
					\mathbf C_p
					&=\mathbf J_p\mathbf R_{\chi,p}\mathbf J_p^H+N_0\mathbf I\\
					&=\sum_{k=1}^K\sum_{q\in\mathcal P\setminus\{p\}}
					\sigma_{kq}^2\mathbf a_{kq}\mathbf a_{kq}^H+N_0\mathbf I,
				\end{aligned}
				\label{eq:full_covariance}
			\end{equation}
			where \mbox{$\mathbf R_{\chi,p}=\operatorname{Cov}(\boldsymbol\chi_p)$}. The second equality follows from independence across interfering symbols. Across two selected rows \mbox{$r$} and \mbox{$s$}, the disturbance covariance has entries
			\begin{equation}
				\begin{aligned}
					{}[\mathbf C_p]_{r,s}
					&=\sum_{k=1}^K\sum_{q\in\mathcal P\setminus\{p\}}
					\sigma_{kq}^2|w_k[q]|^2\\[-1mm]
					&\quad\times H_k^{\rm eff}(r,q;n_k)
					H_k^{\rm eff}(s,q;n_k)^*+N_0\delta_{rs},
				\end{aligned}
				\label{eq:cross_row_covariance}
			\end{equation}
			where \mbox{$r$} and \mbox{$s$} denote the indices in \mbox{$\mathcal B_p$}. Symbols shared by two observations produce cross-row terms; each channel coefficient coherently sums the device's paths. The source assumptions imply
			\begin{equation}
				\mathbb E[\mathbf n_p\mid\mathbf v[p],\mathcal F]=\mathbf0,\quad \operatorname{Cov}(\mathbf n_p\mid\mathbf v[p],\mathcal F)=\mathbf C_p.
				\label{eq:conditional_disturbance}
			\end{equation}
			When the means are known and nonzero, define \mbox{$\boldsymbol\mu_{y,p}=\mathbb E[\mathbf y_p\mid\mathcal F]$} and \mbox{$\boldsymbol\mu_{v,p}=\mathbb E[\mathbf v[p]\mid\mathcal F]$}. Centering the observations gives the affine estimate
			\[
			\widehat s[p]=\mathbf g^H(\mathbf y_p-\boldsymbol\mu_{y,p})+\mathbf1^H\boldsymbol\mu_{v,p}.
			\]}{Generalized least squares (GLS) with positive-definite covariance \mbox{$\mathbf C_p$} minimizes}
		\begin{equation}
			\min_{\mathbf v}\ (\mathbf y_p-\mathbf H_p\mathbf v)^H
			\mathbf C_p^{-1}(\mathbf y_p-\mathbf H_p\mathbf v).
			\label{eq:gls_objective}
		\end{equation}
		{This objective is also the maximum-likelihood criterion when the disturbance is proper complex Gaussian with covariance \mbox{$\mathbf C_p$}.}
		
		\begin{proposition}\label{prop:gls-whiten}
			{Let \mbox{$\mathbf C_p=\mathbf L\mathbf L^H$}, \mbox{$\mathbf H_w=\mathbf L^{-1}\mathbf H_p$}, and \mbox{$\mathbf y_w=\mathbf L^{-1}\mathbf y_p$}. Then~\eqref{eq:gls_objective} is equivalent to
			}\begin{equation}
				\min_{\mathbf v}\ \|\mathbf y_w-\mathbf H_w\mathbf v\|_2^2,
				\label{eq:ols_white}
			\end{equation}
			{where the transformed disturbance \mbox{$\mathbf n_w=\mathbf L^{-1}\mathbf n_p$} has covariance \mbox{$\mathbf I$}.}
		\end{proposition}
		\begin{proof}
			{The identity \mbox{$\mathbf C_p^{-1}=\mathbf L^{-H}\mathbf L^{-1}$} gives the equality of the two objectives.} {Also, \mbox{$\mathbf L^{-1}\mathbf C_p\mathbf L^{-H}=\mathbf I$}.}
		\end{proof}
		
		\begin{corollary}\label{cor:diag-weights}
			If the true covariance is diagonal, \mbox{$\mathbf C_p=\operatorname{diag}(c_r)$}, exact whitening scales row \mbox{$r$} by \mbox{$1/\sqrt{c_r}$}. The objective in~\eqref{eq:ols_white} is then \mbox{$\sum_{r\in\mathcal B_p}|[\mathbf y_p-\mathbf H_p\mathbf v]_r|^2/c_r$}.
		\end{corollary}
		
		{Diagonal reliability weighting with \mbox{$\delta_p\ge0$} uses the diagonal \emph{design covariance}
			\begin{equation}
				\mathbf D_{p,0}=\operatorname{diag}([\mathbf C_p]_{r,r})_{r\in\mathcal B_p},\;\mathbf D_p=\mathbf D_{p,0}+\delta_p\mathbf I.
				\label{eq:diagonal_design}
			\end{equation}
			Pilot-based channel estimates give the corresponding estimated design entries. With $\mathbf D_p=\mathbf L_D\mathbf L_D^H$, define
			$\mathbf H_D=\mathbf L_D^{-1}\mathbf H_p$, $\mathbf y_D=\mathbf L_D^{-1}\mathbf y_p$, $\mathbf G_D=\mathbf H_D^H\mathbf H_D$.
			The disturbance covariance after diagonal scaling is
			\mbox{$\mathbf R_D=\mathbf L_D^{-1}\mathbf C_p\mathbf L_D^{-H}$}, and the scaling becomes exact whitening when \mbox{$\mathbf D_p=\mathbf C_p$}.}
		
		\begin{remark}
			{Define \mbox{$\mathbf G=\mathbf H_w^H\mathbf H_w$} for the fully whitened channel.} {The corresponding Gram matrix for diagonal scaling is \mbox{$\mathbf G_D$}, with disturbance covariance \mbox{$\mathbf R_D$}.}
		\end{remark}

		\subsection{{Linear aggregation combiners}}
		{We estimate the transmitted column sum \mbox{$s[p]=\mathbf1^H\mathbf v[p]$} by \mbox{$\widehat s[p]=\mathbf g^H\mathbf y_p$},} {with \mbox{$\mathbf g$} fixed given \mbox{$\mathcal F$}.}
		\begin{lemma}\label{lem:blue-setup}
			{Under~\eqref{eq:conditional_disturbance}, conditional unbiasedness for every \mbox{$\mathbf v[p]\in\mathbb C^K$} is equivalent to \mbox{$\mathbf H_p^H\mathbf g=\mathbf1$}. This constraint is feasible if and only if \mbox{$\mathbf1\in\mathcal R(\mathbf H_p^H)$}.} {The conditional variance is \mbox{$\mathbf g^H\mathbf C_p\mathbf g$}, giving the BLU problem}
			\begin{equation}
				\min_{\mathbf g}\ \mathbf g^H\mathbf C_p\mathbf g
				\quad\text{s.t.}\quad\mathbf H_p^H\mathbf g=\mathbf1.
				\label{g_H_C_p_g}
			\end{equation}
		\end{lemma}
		\begin{proof}{See Appendix~\ref{A1}.}\end{proof}
		
		{With ideal diagonal pre-equalization in~\eqref{eq:wkp_diag}, we have $w_k[p]H_k^{\rm eff}(p,p;n_k)=c_{\rm tgt}$ for every device. For \mbox{$c_{\rm tgt}\ne0$}, the observation set therefore contains a direct observation of the sum at row \mbox{$p$}. Let \mbox{$\mathbf f_p\in\mathbb C^{L_p}$} select this row within \mbox{$\mathcal B_p$}. Then
			\begin{equation}
				\mathbf H_p^H\mathbf f_p=c_{\rm tgt}^*\mathbf1,
				\qquad \mathbf g_{\rm single}=\frac{\mathbf f_p}{c_{\rm tgt}^*}.
				\label{eq:sum_anchor}
			\end{equation}
			Thus the sum remains estimable when individual symbols are unidentifiable. Under imperfect calibration or clipped inversion, Lemma~\ref{lem:blue-setup} applies to the actual \mbox{$\mathbf H_p$}.

			\begin{proposition}\label{prop:blue}
				Under Lemma~\ref{lem:blue-setup}, suppose \mbox{$\mathbf1\in\mathcal R(\mathbf H_p^H)$}. The unique BLU combiner is
				\begin{equation}
					\mathbf g_{\rm BLU}=\mathbf L^{-H}\mathbf H_w\mathbf G^\dagger\mathbf1,\quad \widehat s_{\rm BLU}[p]=\mathbf g_{\rm BLU}^H\mathbf y_p,
					\label{eq:blue-solution}
				\end{equation}
				where \mbox{$(\cdot)^\dagger$} denotes the Moore--Penrose pseudoinverse. Full column rank of \mbox{$\mathbf H_w$} gives \mbox{$\mathbf G\succ0$} and \mbox{$\mathbf G^\dagger=\mathbf G^{-1}$}. More generally, for the rank-\mbox{$r_H$} compact singular value decomposition \mbox{$\mathbf H_w=\mathbf U_{r_H}\boldsymbol\Sigma_{r_H}\mathbf V_{r_H}^H$},
				\begin{equation}
					\mathbf V_{r_H}\mathbf V_{r_H}^H\mathbf1=\mathbf1,\quad \mathbf g_{\rm BLU}=\mathbf L^{-H}\mathbf U_{r_H} \boldsymbol\Sigma_{r_H}^{-1}\mathbf V_{r_H}^H\mathbf1,
					\label{eq:blu_svd}
				\end{equation}
				where the first identity expresses estimability in SVD coordinates.
				
		\end{proposition}}
		\begin{proof}{See Appendix~\ref{A2}.}\end{proof}
		
		\begin{lemma}\label{lem:blu-consistency}
			{Under Proposition~\ref{prop:blue}, for every fixed target vector,
				\begin{equation}
					\mathbb E[\widehat s_{\rm BLU}[p]\mid\mathbf v[p],\mathcal F]=s[p].
					\label{eq:blu_unbiased_final}
				\end{equation}
				Its conditional MSE equals its variance and satisfies
				\begin{equation}
					\begin{aligned}
						\mathrm{MSE}_{\rm BLU}(p)
						&\triangleq\mathbb E[|\widehat s_{\rm BLU}[p]-s[p]|^2\mid\mathbf v[p],\mathcal F]\\
						&=\mathbf1^H\mathbf G^\dagger\mathbf1
						\le\frac{K}{\lambda_{\min}^{+}(\mathbf G)},
					\end{aligned}
					\label{eq:blu_nmse_upper_simple}
				\end{equation}
				where \mbox{$\lambda_{\min}^{+}(\mathbf G)$} is its smallest positive eigenvalue. Under~\eqref{eq:sum_anchor}, optimality also gives
				\begin{equation}
					\mathrm{MSE}_{\rm BLU}(p)\le
					\frac{\mathbf f_p^H\mathbf C_p\mathbf f_p}{|c_{\rm tgt}|^2}.
					\label{eq:blu_anchor_bound}
			\end{equation}}
			{The MSE of the device average is this quantity divided by \mbox{$K^2$}; averaging over active columns adds the factor \mbox{$1/|\mathcal P|$}.}
		\end{lemma}
		\begin{proof}{See Appendix~\ref{L2}.}\end{proof}

		\begin{proposition}\label{prop:lmmse}
			{Suppose \mbox{$\mathbb E[\mathbf v[p]]=\mathbf0$}, \mbox{$\operatorname{Cov}(\mathbf v[p])=\sigma_v^2\mathbf I$} with \mbox{$\sigma_v^2>0$}, and \mbox{$\mathbb E[\mathbf n_p\mathbf v[p]^H]=\mathbf0$}. Let \mbox{$\lambda=1/\sigma_v^2$} be the source prior precision. With the true covariance whitening of Proposition~\ref{prop:gls-whiten}, the estimator minimizing \mbox{$\mathbb E[|s[p]-\mathbf g^H\mathbf y_p|^2]$} over all complex-linear combiners is}
			\begin{gather}
				{\mathbf w_{\rm L}=(\mathbf G+\lambda\mathbf I)^{-1}\mathbf1,}
				{\qquad\lambda>0,}
				\label{eq:lmmse-w}\\
				{\mathbf g_{\rm L}=\mathbf L^{-H}\mathbf H_w\mathbf w_{\rm L},
					\qquad\widehat s_{\rm L}[p]=\mathbf g_{\rm L}^H\mathbf y_p.}
				\label{eq:lmmse-g}
			\end{gather}
			{For any rank, \mbox{$\lambda>0$} gives \mbox{$\mathbf G+\lambda\mathbf I\succ0$}.}

		\end{proposition}
		\begin{proof}{See Appendix~\ref{A3}.}\end{proof}
		
		{\begin{lemma}\label{lem:lmmse-mse}
				Under Proposition~\ref{prop:lmmse}, the source-averaged MSE is
				\begin{equation}
					\mathrm{MSE}_{\rm L}(p)=\mathbf1^H(\mathbf G+\lambda\mathbf I)^{-1}\mathbf1.
					\label{eq:lmmse_mse_closed}
				\end{equation}
				If the assumptions of Proposition~\ref{prop:blue} also hold, then
				\mbox{$\mathrm{MSE}_{\rm BLU}(p)=\mathbf1^H\mathbf G^\dagger\mathbf1$}, and, for \mbox{$\lambda>0$},
				\begin{equation}
					\mathrm{MSE}_{\rm L}(p)<\mathrm{MSE}_{\rm BLU}(p).
					\label{eq:lmmse_tightens_blu_mse}
				\end{equation}
				The two MSE expressions coincide as the prior precision \mbox{$\lambda\downarrow0$} for fixed \mbox{$\mathbf G$} satisfying \mbox{$\mathbf1\in\mathcal R(\mathbf G)$}. If this condition fails, the finite-prior LMMSE estimator remains well defined.
		\end{lemma}}
		\begin{proof}{See Appendix~\ref{L3}.}\end{proof}
		
		{The regularized diagonal-covariance design uses the combiner family
			\begin{equation}
				\mathbf g_{D,\theta}=\mathbf L_D^{-H}\mathbf H_D
				(\mathbf G_D+\theta\mathbf I)^{-1}\mathbf1.
				\label{eq:design_combiner}
			\end{equation}
			Equation~\eqref{eq:design_combiner} uses \mbox{$\theta>0$}. At \mbox{$\theta=0$} and \mbox{$\mathbf1\in\mathcal R(\mathbf H_p^H)$}, define
			\begin{equation}
				\mathbf g_{D,0}=\mathbf L_D^{-H}\mathbf H_D\mathbf G_D^\dagger\mathbf1.
				\label{eq:diagonal_pseudoinverse}
			\end{equation}
			This combiner minimizes the design variance \mbox{$\mathbf g^H\mathbf D_p\mathbf g$} subject to unbiasedness and has actual variance \mbox{$\mathbf g_{D,0}^H\mathbf C_p\mathbf g_{D,0}$}. We use \mbox{$\delta_p=10^{-3}\operatorname{tr}(\mathbf D_{p,0})/L_p+10^{-9}$} for diagonal loading in the unit-variance implementation.
			The unregularized combiner is evaluated from the SVD of the scaled channel. Numerical rank determination discards singular values at or below \mbox{$\vartheta=\max(L_p,K)\epsilon_{\rm mach}\sigma_1$}, where \mbox{$\sigma_1$} is the largest singular value and \mbox{$\epsilon_{\rm mach}$} is machine precision. If \mbox{$\mathbf V_\vartheta$} contains the retained right singular vectors, the relative constraint residual is
			\begin{equation}
				\rho_\vartheta=\frac{\|(\mathbf I-\mathbf V_\vartheta\mathbf V_\vartheta^H)\mathbf1\|_2}{\sqrt K}.
				\label{eq:numerical_estimability}
			\end{equation}
			In the truncated-SVD combiner, the discarded target component gives \mbox{$\mathbf b=(\mathbf I-\mathbf V_\vartheta\mathbf V_\vartheta^H)\mathbf1$} in~\eqref{eq:actual_combiner_mse}.
			
			If \mbox{$d_{\max}$} and \mbox{$d_{\min}$} are the extreme eigenvalues of \mbox{$\mathbf G_D$}, a target condition number \mbox{$\kappa_\star>1$} gives the lower bound
			\begin{equation}
				\theta_\kappa=\max\!\left\{0,
				\frac{d_{\max}-\kappa_\star d_{\min}}{\kappa_\star-1}\right\}.
				\label{eq:condition_loading}
			\end{equation}
			We can readily show that any \mbox{$\theta\ge\max\{\theta_0,\theta_\kappa\}$} with \mbox{$\theta_0>0$} ensures \mbox{$\kappa_2(\mathbf G_D+\theta\mathbf I)\le\kappa_\star$}, and we set \mbox{$\kappa_\star=10^6$} as the conditioning target. The BLU-based ridge design takes a positive base loading \mbox{$\theta_0=\mu_p$}, while the LMMSE-based design takes \mbox{$\theta_0=1/\sigma_v^2$}. The regularized SVD implementation applies the factors \mbox{$\sigma_j/(\sigma_j^2+\theta)$}, which remain bounded as singular values approach zero. When \mbox{$\mathbf H_p=\mathbf0$}, it returns the zero-mean prior estimate with \mbox{$\mathbf g=\mathbf0$}. The same construction applies to full covariance whitening by replacing \mbox{$\mathbf D_p$} with \mbox{$\mathbf C_p$}. For \mbox{$\theta>0$}, the constraint residual and conditional bias are
			\begin{equation}
				\begin{aligned}
					\mathbf H_p^H\mathbf g_{D,\theta}
					&=\mathbf1-\theta(\mathbf G_D+\theta\mathbf I)^{-1}\mathbf1,\\
					\mathbb E[\widehat s_{D,\theta}-s[p]\mid\mathbf v[p],\mathcal F]
					&=-\theta\mathbf1^H(\mathbf G_D+\theta\mathbf I)^{-1}\mathbf v[p].
				\end{aligned}
				\label{eq:regularization_bias}
			\end{equation}
			Given any fixed combiner, let \mbox{$\mathbf b=\mathbf1-\mathbf H_p^H\mathbf g$}. Under zero-mean target symbols with covariance \mbox{$\mathbf R_{v,p}$} and zero target--disturbance cross covariance, the actual MSE is
			\begin{equation}
				\begin{aligned}
					\mathbb E[|\widehat s-s[p]|^2\mid\mathcal F]
					&=\mathbf b^H\mathbf R_{v,p}\mathbf b+\mathbf g^H\mathbf C_p\mathbf g\\
					&\stackrel{(a)}{=}\sigma_v^2\|\mathbf b\|_2^2+\mathbf g^H\mathbf C_p\mathbf g,
				\end{aligned}
				\label{eq:actual_combiner_mse}
			\end{equation}
			where (a) holds under \mbox{$\mathbf R_{v,p}=\sigma_v^2\mathbf I$}. Equation~\eqref{eq:actual_combiner_mse} characterizes aggregation error using the channel and disturbance covariance. Upon setting \mbox{$\mathbf D_p=\mathbf C_p$} and \mbox{$\theta=1/\sigma_v^2$} in~\eqref{eq:design_combiner}, we recover the LMMSE combiner in \textbf{Proposition~\ref{prop:lmmse}}.
			
			Full-observation processing estimates all active-column sums through one covariance factorization. Let \mbox{$\mathbf E_{\mathcal P}\in\mathbb C^{N\times M}$} collect the active canonical basis vectors, and define \mbox{$\mathbf u_k=\mathbf E_{\mathcal P}^H\mathbf v_k$} and \mbox{$\mathbf A_k=\mathbf H_k^{\rm eff}(n_k)\mathbf W_k\mathbf E_{\mathcal P}$}. Then \mbox{$\mathbf y=\sum_k\mathbf A_k\mathbf u_k+\tilde{\mathbf z}$} and the target is \mbox{$\mathbf s_{\mathcal P}=\sum_k\mathbf u_k$}. With independent zero-mean source vectors of known covariance \mbox{$\mathbf R_{u,k}$},
			\begin{equation}
				\begin{aligned}
					\mathbf R_y&=\sum_{k=1}^K\mathbf A_k\mathbf R_{u,k}\mathbf A_k^H+N_0\mathbf I,\\
					\mathbf C_{ys}&=\sum_{k=1}^K\mathbf A_k\mathbf R_{u,k},\qquad
					\mathbf R_s=\sum_{k=1}^K\mathbf R_{u,k}.
				\end{aligned}
				\label{eq:joint_covariances}
			\end{equation}
			The complex-linear LMMSE estimate and its total conditional MSE are
			\begin{equation}
				\begin{gathered}
					\widehat{\mathbf s}_{\mathcal P}=\mathbf V_{\rm F}\mathbf y,\qquad
					\mathbf V_{\rm F}=\mathbf C_{ys}^H\mathbf R_y^{-1},\\
					\mathbb E[\|\widehat{\mathbf s}_{\mathcal P}-\mathbf s_{\mathcal P}\|^2\mid\mathcal F]
					=\operatorname{tr}(\mathbf R_s-\mathbf C_{ys}^H\mathbf R_y^{-1}\mathbf C_{ys}).
				\end{gathered}
				\label{eq:joint_lmmse}
			\end{equation}
			Since \mbox{$N_0>0$}, \mbox{$\mathbf R_y$} is positive definite. Its Cholesky factors solve \mbox{$\mathbf R_y\mathbf X=\mathbf C_{ys}$} for all \mbox{$M$} right-hand sides, giving \mbox{$\mathbf V_{\rm F}=\mathbf X^H$}. When the active columns are independent and have common variance, each output component equals Proposition~\ref{prop:lmmse} evaluated on all \mbox{$N$} rows. A local-band combiner belongs to the feasible set of linear estimators with full observation. Thus, for fixed transmit weights and exact population statistics, full-observation LMMSE has no larger conditional MSE than any local-band complex-linear combiner, at the cost of a shared full-observation covariance factorization.}}

	{\subsection{{Joint chirp and transmit-layout selection}}\label{subsec:joint_config}
		{The calibrated transmitter can adapt its common chirp parameter and active-column layout to the channel. Let \mbox{$\mathcal C_{\rm cfg}$} be a finite codebook of common chirp parameters and active-column layouts with fixed \mbox{$M=|\mathcal P|$}, \mbox{$c_2$}, and energy budget, and let \mbox{$\varpi=(M_1,\mathcal P)$} denote a candidate configuration. Each candidate uses the shifts and weights in~\eqref{eq:def_nk_mode} and~\eqref{eq:wkp_diag}, computed from the calibrated channel before observing the data. All devices use the same ordered layout\Rtwo{, whose indices carry no source-information bits.}
			\Rtwo{For each candidate $\varpi$, the normalized MSE of the full-observation LMMSE estimator in~\eqref{eq:joint_lmmse} is
				\[
				J_{\rm F}(\varpi)\triangleq
				\frac{\operatorname{tr}\!\left(\mathbf R_s-\mathbf C_{ys}^{H}\mathbf R_y^{-1}\mathbf C_{ys}\right)}{MK^2},
				\]
				where the covariances in~\eqref{eq:joint_covariances} are evaluated for $\varpi$.}
			With independent unit-variance active inputs, the center-row score is
			\begin{equation}
				J_{\rm ctr}(\varpi)=\frac{1}{MK^2}\sum_{j=1}^M
				\left(K-\frac{|[\mathbf C_{ys}(\varpi)]_{p_j,j}|^2}
				{[\mathbf R_y(\varpi)]_{p_j,p_j}}\right),
				\label{eq:config_center_score}
			\end{equation}
			where \mbox{$p_j$} is the \mbox{$j$}th active index and the candidate covariances follow~\eqref{eq:joint_covariances}. This score is the exact MSE of scalar LMMSE estimates at the center rows under the channel and source statistics used in these covariances, including interference from every active input. Since these scalar filters are feasible full-observation filters, \Rtwo{we have $J_{\rm F}(\varpi)\le J_{\rm ctr}(\varpi)$.} We choose \mbox{$\varpi^\star\in\arg\min_{\varpi\in\mathcal C_{\rm cfg}}J_{\rm ctr}(\varpi)$}, breaking ties by codebook order, and construct the full-observation receiver once. Thus the selection minimizes a tractable upper bound on the modeled full-observation error, saving the full-covariance factorizations for unselected candidates.
			
			For fixed path parameters, even \mbox{$N$}, and integer \mbox{$M_1$}, the candidate channels admit an exact peak search. Let \mbox{$d=(r-q)_N$} and define
			\begin{equation}
				\begin{aligned}
					\psi_{k,i}[d]&=\mathcal D_N(-d-\nu_{k,i}-M_1l_{k,i}),\\
					\varphi_{k,i}[q]&=h_{k,i}e^{j2\pi(c_1l_{k,i}^2-ql_{k,i}/N)}.
				\end{aligned}
				\label{eq:config_path_factors}
			\end{equation}
			Then, the kernel in~\eqref{eq:exact_path_kernel} can be rewritten as
			\begin{equation}
				\mathbf H_k^{\rm D}[r,q]=e^{j2\pi c_2(q^2-r^2)}
				\sum_i\psi_{k,i}[(r-q)_N]\varphi_{k,i}[q].
				\label{eq:config_separated_kernel}
			\end{equation}
			The difference-coordinate envelope \mbox{$U_k[d]=\sum_i|h_{k,i}|\,|\psi_{k,i}[d]|$} bounds every column magnitude at a fixed chirp. Let \mbox{$\mathcal Q$} be the union of candidate active layouts, \mbox{$\mathcal E$} the evaluated difference indices, and \mbox{$\mathcal Z_{kq}[d]=\sum_i\psi_{k,i}[d]\varphi_{k,i}[q]$}.
			
			\begin{proposition}[Exact peak-search stopping condition]\label{prop:config_peak}
				All required column peaks are contained in \mbox{$\mathcal E$} if
				\begin{equation}
					\max_{d\notin\mathcal E}U_k[d]
					<
					\min_{q\in\mathcal Q}\max_{d\in\mathcal E}|\mathcal Z_{kq}[d]|.
					\label{eq:config_peak_stop}
				\end{equation}
			\end{proposition}
			\begin{proof}
				The triangle inequality gives \mbox{$|\mathcal Z_{kq}[d]|\le U_k[d]$}. Under~\eqref{eq:config_peak_stop}, every unevaluated magnitude is smaller than the current maximum in every required column. Multiplication by the unit-modulus phase in~\eqref{eq:config_separated_kernel} preserves those maxima.
			\end{proof}
			We visit differences in decreasing envelope order, doubling the evaluated count until~\eqref{eq:config_peak_stop} holds or all \mbox{$N$} differences are evaluated. Tied peaks use the smallest receive-row index after mapping \mbox{$r=(q+d)_N$}. The resulting peaks determine the original cyclic alignment; we then evaluate center blocks for all layouts together. Only the selected candidate requires the full \mbox{$N\times M$} effective blocks and covariance factorization. All kernel terms needed for the score and final receiver are retained.}
		
		\subsection{CSI error model}
		\label{subsec:ce_model}}
	
	{{To assess the sensitivity of AFDM--AirComp to imperfect channel knowledge, we adopt an \mbox{$\epsilon$}-controlled random perturbation model at the multi-path parameter level, inspired by bounded CSI uncertainty formulations in the literature~\cite{Qian2023BlockWiseIM}. Specifically, for each device \mbox{$k$}, let the true channel be characterized by the path set
			\mbox{$
				\{h_{k,i},\, l_{k,i},\, \nu_{k,i}\}_{i=1}^{P_k},
				$}
			where \mbox{$h_{k,i}$}, \mbox{$l_{k,i}$}, and \mbox{$\nu_{k,i}$} denote the complex gain, integer delay tap, and normalized Doppler of the \mbox{$i$}-th path, respectively. The imperfect CSI available at the fusion center is constructed by perturbing these true path parameters as follows. 	First, the path gain is perturbed according to
			\mbox{$
				\hat h_{k,i} = h_{k,i} + \Delta h_{k,i},
				$}
		}{where \mbox{$\Delta h_{k,i}=\epsilon|h_{k,i}|e_{k,i}$} and \mbox{$e_{k,i}\sim\mathcal{CN}(0,1)$}.}
		{Second, the Doppler is perturbed as
			\mbox{$
				\hat \nu_{k,i} = \nu_{k,i} + \Delta \nu_{k,i},
				$}}
		{where \mbox{$\Delta\nu_{k,i}\sim\mathcal U[-\epsilon,\epsilon]$}.}}

	Third, the integer delay tap is perturbed through a discrete mismatch rule. For each path \mbox{$(k,i)$}, the estimated tap is generated as
	{\begin{equation}
			\hat l_{k,i}=
			\begin{cases}
				\min\!\bigl(\max(l_{k,i}+\delta_{k,i},0),{l_{\max}}\bigr),&\text{prob. }\epsilon,\\
				l_{k,i},&\text{prob. }1-\epsilon.
			\end{cases}
	\end{equation}}where $\delta_{k,i}\in\{-1,+1\}$ is drawn with equal probability. {The one-tap perturbation is attempted with probability \mbox{$\epsilon$}; clipping can retain the original tap at the support boundaries. The gain, Doppler, and delay perturbations are independent across devices and paths and independent of the transmitted data.}
	
	{{The perturbed path set defines \mbox{$\hat{\mathbf H}_k^{\rm D}$} through~\eqref{eq:def_Hk_matrix} and hence \mbox{$\hat{\mathbf H}_k^{\mathrm{eff}}(n_k)=\hat{\mathbf H}_k^{\rm D}\mathbf P^{n_k}$}. Calibration and receiver construction use this estimated channel to determine the dominant rows and shifts~\eqref{eq:def_nk_mode}, reference gain~\eqref{eq:def_ctgt}, weights~\eqref{eq:wkp_diag}--\eqref{eq:def_Wk}, }{the observation-set channel and design covariance in~\eqref{eq:design_combiner}. Bias and MSE are evaluated under the true channel and disturbance statistics using~\eqref{eq:actual_combiner_mse}, capturing both calibration and combining mismatch.}\looseness=-1\par}

	{{Residual timing and carrier-frequency offsets perturb calibration and combining.} {An integer timing offset \mbox{$\tau_k$} changes the nominal DAFT locations; the circular-block model requires \mbox{$0\le l_{k,i}+\tau_k\le L_{\rm cp}<N$} for every path relative to the receive window, with the CPP phase evaluated at that effective delay.} {Uncompensated timing errors shift the dominant-row estimates \mbox{$p_k^\star(q)$} and frame shifts \mbox{$n_k$}, causing misalignment and reducing coherent aggregation accuracy. Residual carrier-frequency offsets perturb channel coefficients and spread energy across neighboring rows. Timing/CFO calibration establishes the reference for channel construction.} {Residual channel mismatch enters the actual MSE in~\eqref{eq:actual_combiner_mse}, whereas regularization controls the conditioning of the design solve.}

		\subsection{Complexity analysis}\label{subsec:complexity}
		{Let \mbox{$n_{\rm ch}$} and \mbox{$n_{\rm lay}$} count chirps and layouts, \mbox{$U_Q=|\mathcal Q|$}, and \mbox{$J_{k,M_1}\le N$} count evaluated differences. Path tables and envelope sorting cost \mbox{$\mathcal O(n_{\rm ch}\sum_k(P_kN+N\log N))$}; peak evaluation costs \mbox{$\mathcal O(\sum_{M_1,k}P_kJ_{k,M_1}U_Q)$}. Center blocks cost \mbox{$\mathcal O(n_{\rm ch}n_{\rm lay}M^2\sum_kP_k)$}, followed by \mbox{$\mathcal O(NM\sum_kP_k)$} for the selected blocks and the full-observation receiver construction described below.

			We count receiver construction given the calibrated coefficient matrices, separately from channel estimation, waveform-domain matrix formation, and application to data. A diagonal design pre-accumulates \mbox{$\sum_{k,q}|[\mathbf A_k]_{r,q}|^2$} at a cost of \mbox{$\mathcal O(KNM)$}.} {The desired-column contribution is subtracted to obtain the disturbance energy.} {The fixed circular-distance orderings can be prepared in advance in \mbox{$\mathcal O(N)$} per target. An economy SVD of the \mbox{$L_p\times K$} diagonally scaled channel costs \mbox{$\mathcal O(L_pK^2)$} for \mbox{$L_p\ge K$};} {a Gram-matrix solve has cost \mbox{$\mathcal O(L_pK^2+K^3)$}.}
		
		{The joint receiver forms \mbox{$\mathbf R_y$} in~\eqref{eq:joint_covariances} at a cost of \mbox{$\mathcal O(KN^2M)$} with independent active columns. One Cholesky factorization costs \mbox{$\mathcal O(N^3)$}, and the \mbox{$M$} right-hand sides cost \mbox{$\mathcal O(N^2M)$}. Its storage is \mbox{$\mathcal O(N^2+NM)$} in addition to the coefficient matrices. Applying the resulting filter costs \mbox{$\mathcal O(NM)$} per data block. The diagonal approximation simplifies covariance representation, while shared full-observation factorization avoids repeating a solve for each target. The resulting implementation costs are summarized in Table~\ref{tab:complexity}.}
		
		\begin{table}[t]
			\centering\small
			\caption{Receiver-construction orders given calibrated coefficients. Here \mbox{$\bar L=M^{-1}\sum_pL_p\ge K$}.
			}
			\label{tab:complexity}
			\renewcommand{\arraystretch}{1.15}
			\begin{tabular}{@{}l l@{}}
				\toprule
				Receiver & Per-frame construction\\
				\midrule
				Single row & \mbox{$\mathcal O(M)$}\\
				Diagonal, target-wise SVD & \mbox{$\mathcal O(KNM+M\bar L K^2)$}\\
				Joint full-observation LMMSE & \mbox{$\mathcal O(KN^2M+N^3)$}\\
				\bottomrule
			\end{tabular}
			
		\end{table}
		
		{An optional AFDM refinement retains the cyclic shifts \mbox{$n_k$} and optimizes the nonzero transmit coefficients using the same objective as the OTFS matrix design~\cite{XHuang}:
			\begin{equation}
				\begin{aligned}
					J(\mathbf V,\{\mathbf B_k\})
					&=\sum_{k=1}^K\|\mathbf V\mathbf H_k^{\rm wf}\mathbf B_k-\mathbf I_M\|_F^2
					+N_0\|\mathbf V\|_F^2,\\
					&\hspace{-1em}\|\mathbf B_k\|_F^2\le E_{\max},\qquad k=1,\ldots,K.
				\end{aligned}
				\label{eq:waveform_ao_objective}
			\end{equation}
			Here \mbox{$\mathbf H_k^{\rm wf}$} is the waveform-domain channel before the data-index shift. Let \mbox{$p_m$} be the \mbox{$m$}th active index and let \mbox{$\mathbf E_k$} contain the canonical columns at \mbox{$[p_m+n_k]_N$}. AFDM uses \mbox{$\mathbf B_k=\mathbf E_k\operatorname{diag}(\mathbf w_k)$}, whereas S3 allows a dense \mbox{$N\times M$} matrix. Define \mbox{$\mathbf F_k=\mathbf H_k^{\rm wf}\mathbf E_k$} and \mbox{$g_{km}=[\mathbf F_k]_{p_m,m}$}. Initialize the powers by setting
			\[
			a_k=\frac1M\sum_m|g_{km}|,\qquad
			d_k=\frac1M\sum_{r\in\mathcal P}\sum_m|[\mathbf F_k]_{r,m}|^2.
			\]
			Following the scalar power/scaling principle of~\cite{XHuang}, choose nonnegative \mbox{$\zeta_{\rm pc}$} and \mbox{$0\le\rho_k\le E_{\max}/M$} to minimize
			\[
			K+\zeta_{\rm pc}^2\left(\sum_kd_k\rho_k+N_0\right)-2\zeta_{\rm pc}\sum_ka_k\sqrt{\rho_k},
			\]
			and initialize \mbox{$w_{km}=\sqrt{\rho_k}\exp(-j\arg g_{km})$}. This scalar \mbox{$\zeta_{\rm pc}$} only initializes the design, and the receive update uses all observations.}\looseness=-1\par

		{For fixed \mbox{$\mathbf V$}, let \mbox{$\mathbf Q_k=\mathbf V\mathbf F_k$}. The constrained coefficient update is
			\[
			w_{km}=\frac{\Rtwo{[\mathbf Q_k]_{m,m}^{*}}}
			{\|[\mathbf Q_k]_{:,m}\|_2^2+\upsilon_k},
			\quad
			\upsilon_k\left(\|\mathbf w_k\|_2^2-E_{\max}\right)=0,
			\]
			where \mbox{$\upsilon_k\ge0$} is found by a scalar search when the unconstrained coefficients exceed the energy ceiling. A zero denominator is assigned a zero coefficient. Given the updated \mbox{$\mathbf A_k=\mathbf F_k\operatorname{diag}(\mathbf w_k)$}, the receive update is the joint LMMSE filter in~\eqref{eq:joint_lmmse}. We denote power initialization followed by three alternating transmit/receive updates by AFDM-PC3. It uses the established scalar power and alternating-minimization tools on the AFDM-aligned transmit support. Its refined weights need not maintain the common center-row coefficient of the calibrated design; we evaluate the aggregation MSE from the resulting \mbox{$\mathbf A_k$} and full receive covariance.
			
			For \mbox{$M\le N$}, one AFDM coefficient/receiver sweep costs \mbox{$\mathcal O(KN^2M+N^3+KJ_\upsilon M)$} in dense arithmetic, where \mbox{$J_\upsilon$} counts scalar multiplier iterations. The dense S3 implementation has the same upper-order sweep bound when the rank-\mbox{$M$} device subproblem is solved in the output dimension; its right-singular-vector initialization adds \mbox{$\mathcal O(KN^3)$}. Transceiver design time depends on the initialization, update budget, and implementation. Applying the AFDM coefficient matrix requires \mbox{$\mathcal O(M)$} operations per device before waveform synthesis, whereas a dense \mbox{$N\times M$} matrix requires \mbox{$\mathcal O(NM)$}. The transceiver design-time measurements from Section~\ref{subsec:waveform_comparison} include the respective initialization and transmit/receive updates.}}

	{\begin{table}[t]
			\centering
			\caption{{Reference parameters for the AFDM experiments.}}
			\label{tab:sim_params}
			\small
			\begin{tabular}{@{}l l r@{}}
				\toprule
				{\textbf{Symbol}} & {\textbf{Meaning}} & {\textbf{Value}}\\
				\midrule
				{\mbox{$N$}} & {Useful blocklength} & {\mbox{$128$}}\\
				{\mbox{$K$}} & {Number of devices} & {\mbox{$35$}}\\
				{\mbox{$B_{\rm I},M$}} & {Active spacing and count} & {\mbox{$5,26$}}\\
				\mbox{$\mathrm{SNR}_{\rm ref}$} & Reference SNR (dB) & \mbox{$20$}\\
				\mbox{$E_{\max}$} & Useful-block energy budget & \mbox{$1$}\\
				\mbox{$\alpha_{\max}^{\rm des}$} & Design integer Doppler & \mbox{$3$}\\
				{\mbox{$\alpha_{\max}$}} & {Actual integer Doppler} & {\mbox{$3$}}\\
				{\mbox{$\xi_\nu=k_\nu$}} & {Nominal guard half-width} & {\mbox{$2$}}\\
				\mbox{$D_{\min},l_{\max}$} & Delay spacing and support & \mbox{$1,10$}\\
				\mbox{$L_{\rm cp}$} & CPP length & \mbox{$10$}\\
				\mbox{$\lambda_P$} & Poisson path-count mean & \mbox{$2.2$}\\
				{\mbox{$P_{\min},P_{\max}$}} & {Path-count limits} & {\mbox{$1,6$}}\\
				{\mbox{$K_{\rm main}^{\rm dB}$}} & {Main-to-other power ratio} & {\mbox{$10$}}\\
				\mbox{$M_1$} & Odd-grid slope index & \mbox{$11$}\\
				\mbox{$c_1,c_2$} & Chirp parameters & \mbox{$11/(2N),1/(2N)$}\\
				\mbox{$\epsilon$} & CSI perturbation level & \mbox{$0$}\\
				\mbox{$T,B$} & Channels and blocks/channel & \mbox{$1000,10$}\\
				\bottomrule
			\end{tabular}
	\end{table}}

	{\section{{Simulation Results}}\label{sec:sim}
		
		\subsection{{Channel, source, and receiver settings}}\label{subsec:simulation_settings}
		
		{We use normalized QPSK symbols on the active columns, while the statistical expressions in Section~IV apply to other source distributions satisfying the stated moments and independence properties. Unless otherwise specified, we use the parameters in Table~\ref{tab:sim_params}. The real-source experiment specifies its task and total-energy budget separately in Section~\ref{subsec:digital_comparison}. The active-column set is \mbox{$\mathcal P=\{mB_{\rm I}:m=0,\ldots,\lfloor(N-1)/B_{\rm I}\rfloor\}$}, with \mbox{$M=\lfloor(N-1)/B_{\rm I}\rfloor+1$}.}
		
		{The path count follows a clipped Poisson distribution with parameters in Table~\ref{tab:sim_params}. Conditional on the count, we sample the integer delay set uniformly from subsets of \mbox{$\{0,\ldots,l_{\max}\}$} that satisfy the spacing \mbox{$D_{\min}$}. Integer Dopplers are uniform on \mbox{$\{-\alpha_{\max},\ldots,\alpha_{\max}\}$}, and fractional offsets are independent and uniform on \mbox{$[-\tfrac12,\tfrac12)$}. }{Order the delays so that \mbox{$l_{k,1}$} is the earliest path. With \mbox{$\kappa_{
					\rm main}=10^{K_{\rm main}^{\rm dB}/10}$}, the gain variances for \mbox{$P_k>1$} are
			\begin{equation}
				\begin{aligned}
					\beta_{k,1}&=\frac{\kappa_{\rm main}}{1+\kappa_{\rm main}},\\
					\beta_{k,i}&=\frac{1}{1+\kappa_{\rm main}}
					\frac{e^{-(l_{k,i}-l_{k,1})/\tau_d}}
					{\sum_{j=2}^{P_k}e^{-(l_{k,j}-l_{k,1})/\tau_d}},\quad i>1,
				\end{aligned}
				\label{eq:simulation_pdp}
			\end{equation}
			where \mbox{$\tau_d=\max(1,l_{\max}/6)$}. For \mbox{$P_k=1$}, \mbox{$\beta_{k,1}=1$}. The gains \mbox{$h_{k,i}\sim\mathcal{CN}(0,\beta_{k,i})$} are independent, and their total expected power is one per device. The fixed chirp design uses \mbox{$\alpha_{\max}^{\rm des}=3$}, \mbox{$\xi_\nu=2$}, and \mbox{$D_{\min}^{\rm des}=1$}, giving \mbox{$M_1=11$} from~\eqref{eq:c1-choice}. We set \mbox{$c_1=M_1/(2N)$} and \mbox{$c_2=1/(2N)$}. In the Doppler sweep, these design values stay fixed as the actual \mbox{$\alpha_{\max}$} varies. In the CSI sweep, calibration and receive combining use the perturbed channel of Section~\ref{subsec:ce_model}, while signal propagation and error evaluation use the true channel. The reference SNR is defined by the transmit-energy ratio
			\begin{equation}
				\mathrm{SNR}_{\rm ref}=10\log_{10}\!\left(\frac{E_{\max}}{N N_0}\right),
				\quad
				N_0=\frac{E_{\max}}{N\,10^{\mathrm{SNR}_{\rm ref}/10}}.
				\label{eq:simulation_snr}
			\end{equation}
			Each device has the conditional expected useful-block energy budget \mbox{$E_{\max}=1$}. The plots compare the single-row receiver, three fixed-local designs, and the joint full-observation LMMSE receiver. The fixed-local curves are labeled Fixed-\mbox{$K$} D-ridge, Fixed-\mbox{$K$} D-LMMSE, and Fixed-\mbox{$K$} F-BLU/LMMSE, both diagonal designs use~\eqref{eq:design_combiner} with the loading \mbox{$\delta_p$} in Section~IV-C. Their ridge base and regularization parameters are
			\begin{equation}
				\begin{aligned}
					\eta_p&=\min\!\left\{30,\max\!\left[1,
					\left(\frac{\kappa_2(\mathbf G_D)}{3\times10^4}\right)^{3/2}\right]\right\},\\
					\mu_p&=\max\!\left\{10^{-12},\,0.03\eta_p\frac{\operatorname{tr}(\mathbf G_D)}{K}\right\},\\
					\theta_{\rm R}&=\max\{\mu_p,\theta_\kappa\},\qquad
					\theta_{\rm D}=\max\{1,\theta_\kappa\}.
				\end{aligned}
				\label{eq:simulation_regularization}
			\end{equation}
			Here \mbox{$\theta_\kappa$} is given by~\eqref{eq:condition_loading}; \mbox{$\eta_p=30$} when \mbox{$\mathbf G_D$} is singular. The unit prior precision in \mbox{$\theta_{\rm D}$} follows from the population source variance, and the zero eigenvalues are retained when computing \mbox{$\theta_\kappa$}. The fixed local designs use \mbox{$L_p=K$} with equal circular distances ordered by row index.
			
			The Fixed-\mbox{$K$} F-BLU/LMMSE rule uses the full disturbance covariance on the fixed local set. It evaluates the SVD BLU solution when \mbox{$\rho_\vartheta\le10^{-10}$} and the squared ratio of the largest to the smallest retained singular value is at most \mbox{$10^6$}; otherwise it uses the local LMMSE solution in Proposition~\ref{prop:lmmse}. The numerical rank threshold is specified in~\eqref{eq:numerical_estimability}. The main All-F-LMMSE receiver uses all \mbox{$N$} rows and the joint implementation in~\eqref{eq:joint_lmmse}, with known source covariance and no additional ridge loading. Under imperfect CSI, all designs use channel coefficients and covariances reconstructed from the estimated channel; performance is evaluated using the true channel.
			
			Each point in the fixed-configuration receiver sweeps uses \mbox{$T=1000$} independently generated channels and \mbox{$B=10$} independently generated source/noise blocks per channel. The reported empirical mean-aggregation error is
			\begin{equation}
				{\mathrm{MSE}}
				=\frac{1}{TBMK^2}\sum_{t=1}^{T}\sum_{b=1}^{B}
				\sum_{p\in\mathcal P}
				\left|\widehat s_{t,b}[p]-\sum_{k=1}^{K}v_{k,t,b}[p]\right|^2.
				\label{eq:simulation_empirical_mse}
			\end{equation}
			The factor \mbox{$K^{-2}$} makes this the error of the device average, whose source variance is \mbox{$1/K$}. Standard errors are computed across the \mbox{$T$} channel-level averages. An SNR sweep reuses the channel, source, and unit-variance noise realizations. The five reference points have identical realizations and MSEs.}

		\subsection{{Receiver performance}}\label{subsec:band_results}
		
		\begin{figure*}[!t]
			\centering
			\includegraphics[width=\textwidth]{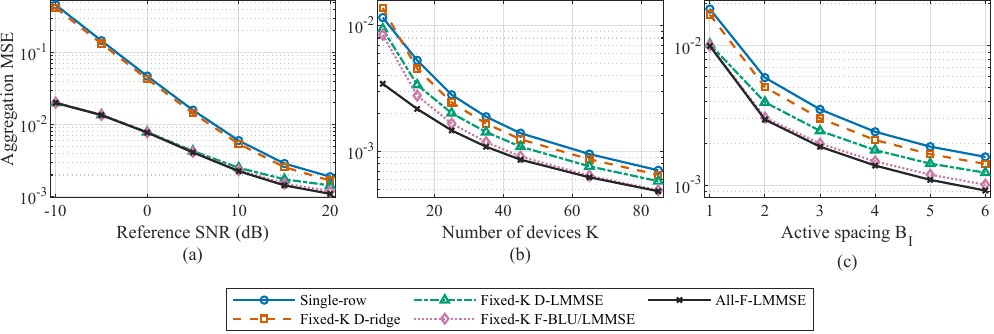}
			\caption{Empirical mean-aggregation MSE versus (a) reference SNR, (b) number of devices, and (c) active-column spacing. Default parameters follow Table~\ref{tab:sim_params}. Fixed-\mbox{$K$} curves use the nearest \mbox{$K$} rows; All-F-LMMSE uses all observations.}
			\label{fig:three_results}
		\end{figure*}
		
		\begin{figure*}[!t]
			\centering
			\includegraphics[width=0.8\textwidth]{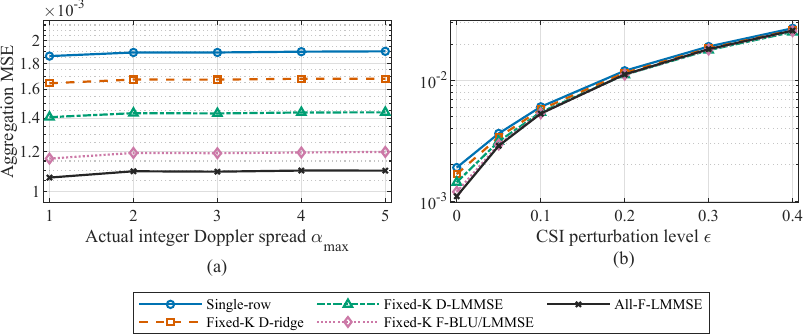}
			\caption{Empirical mean-aggregation MSE versus (a) actual integer-Doppler spread under the fixed design \mbox{$\alpha_{\max}^{\rm des}=3$} and (b) CSI perturbation level. Both sweeps use the reference SNR of 20 dB and the parameters in Table~\ref{tab:sim_params}.}
			\label{fig:robustness_results}
		\end{figure*}
		
		{Figure~\ref{fig:three_results}(a) shows decreasing MSE as the reference SNR increases from \mbox{$-10$} to \mbox{$20$} dB. At the reference point, the single-row, Fixed-\mbox{$K$} D-ridge, Fixed-\mbox{$K$} D-LMMSE, Fixed-\mbox{$K$} F-BLU/LMMSE, and All-F-LMMSE empirical MSEs are \mbox{$1.89\times10^{-3}$}, \mbox{$1.67\times10^{-3}$}, \mbox{$1.43\times10^{-3}$}, \mbox{$1.19\times10^{-3}$}, and \mbox{$1.09\times10^{-3}$}, respectively. All-F-LMMSE uses all observations and their full covariance, lowering the reference MSE by 23.5\% relative to Fixed-\mbox{$K$} D-LMMSE. The single-row noise error is \mbox{$N_0/(K^2|c_{\rm tgt}|^2)$}, which amplifies noise when the calibration gain is small. Since an untruncated Rayleigh path has \mbox{$\mathbb E[|h|^{-2}]=\infty$}, ideal inversion need not have finite fading-averaged MSE;~\eqref{eq:simulation_empirical_mse} reports a finite ensemble. At -10~dB, one channel contributes 54.3\% of the single-row average, versus 0.16\% for All-F-LMMSE. The finite-prior LMMSE receiver limits amplification, with maximum relative standard error 3.58\% across the sweep.}\looseness=-1\par
		
		{Figure~\ref{fig:three_results}(b) varies the device count over $K\in\{5,15,25,35,45,65,85\}$. The mean-aggregation MSE decreases for all receivers. This metric measures the device average, whose source variance is \mbox{$1/K$}; thus its decrease with \mbox{$K$} partly reflects the normalization of the target. At each fixed device count, full-observation covariance combining gives the lowest MSE among the tested receivers by exploiting the available observations and their correlations.
			
			Figure~\ref{fig:three_results}(c) varies \mbox{$B_{\rm I}\in[1,\ldots,6]$}, jointly changing active-column spacing and count. Larger spacing reduces the number of simultaneously active inputs and the resulting inter-column interference, while the fixed useful-block energy budget allows more energy per active input. These coupled effects explain the decreasing MSE; the sweep does not isolate spacing alone. The covariance-aware receivers retain lower aggregation error across the tested spacings.
			
			Figure~\ref{fig:robustness_results}(a) varies \mbox{$\alpha_{\max}$} from 1 to 5 with \mbox{$M_1=11$} fixed. Although values above 3 exceed the nominal design spread, the MSE changes little over this range. Calibration follows the actual channel, and covariance combining accounts for the remaining path leakage, so exceeding the nominal guard does not sharply increase error in these settings.
			
			Figure~\ref{fig:robustness_results}(b) varies $\epsilon\in\{0,0.05,0.1,0.2,0.3,0.4\}$, jointly perturbing gains, Dopplers, and delays. The All-F-LMMSE empirical MSE increases from \mbox{$1.09\times10^{-3}$} at \mbox{$\epsilon=0$} to \mbox{$2.59\times10^{-2}$} at \mbox{$\epsilon=0.4$}. Channel errors affect alignment, transmit weights, and receive covariance, whereas aggregation error is evaluated against the actual target under the true channel. At larger CSI errors, the fixed-local D-LMMSE receiver has slightly lower MSE than All-F-LMMSE, reflecting the sensitivity of full-covariance combining to estimation mismatch.}\looseness=-1\par}
	
	{\subsection{Device-count comparison at reference SNR 20 dB}\label{subsec:waveform_comparison}
		This experiment compares the accuracy and transceiver design time of seven transmit/receive schemes at reference SNR 20~dB as \mbox{$K\in\{5,15,25,35,45,65,85\}$} varies under perfect CSI. OTFS uses a \mbox{$16\times8$} delay--Doppler grid. All schemes occupy 128 useful samples and a 10-sample prefix, carry \mbox{$M=26$} symbols per device, and obey the expected useful-block energy ceiling \mbox{$E_{\max}=1$}. Prefix energy is accounted for separately.
		AFDM fixed-\mbox{$K$}/D-LMMSE and All-F-LMMSE share the calibrated transmitter; AFDM-PC3 uses the optional coefficient refinement in Section~\ref{subsec:complexity}. The OTFS baselines are the scalar power-control scheme (S1) and the joint transmit/receive matrix scheme (S3) of~\cite{XHuang}. The OFDM baselines comprise the diagonal-gain scheme of~\cite{YChenOFDM} and an adaptation of the ICI-aware scalar transmit/receive scheme of~\cite{EvgenidisICI}.
		
		Physical paths, source blocks, and time-domain noise are paired across methods. Error bars are pointwise 95\% normal-approximation intervals from channel-level errors; paired channel differences are used for AFDM comparisons with scalar OTFS and ICI-aware OFDM. The reported MSE is the device-average error in~\eqref{eq:simulation_empirical_mse}, with cross-method comparisons made at fixed \mbox{$K$}.
		
		\begin{figure*}[!t]
			\centering
			\includegraphics[width=0.8\textwidth]{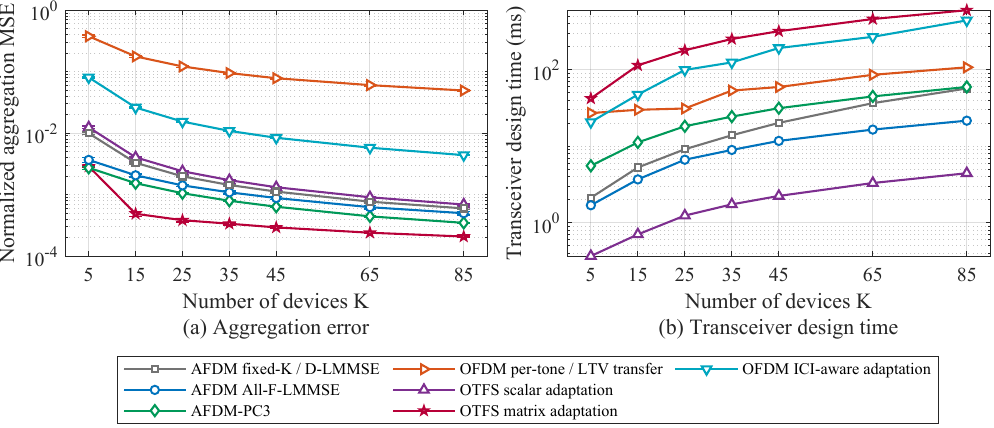}
			\caption{{Device-count comparison at reference SNR 20~dB: (a) normalized aggregation MSE with pointwise channel-based 95\% intervals from 1000 channels and 10 blocks per channel; (b) serial transceiver design time under the tested design settings. Timing uses five channels and three repetitions after warm-up. The OFDM curves distinguish diagonal-gain and ICI-aware designs. AFDM-PC3 includes coefficient refinement.
			}}
			\label{fig:waveform_comparison}

		\end{figure*}

		Fig.~\ref{fig:waveform_comparison}(a) gives All-F-LMMSE 27.8--70.4\% lower MSE than S1; all seven pointwise paired 95\% intervals exclude zero. AFDM-PC3 reduces All-F-LMMSE's MSE by another 25.4--30.3\% at additional transceiver design time. S3 is more accurate for \mbox{$K\ge15$}, but slightly less accurate than PC3 at \mbox{$K=5$} under the tested budget. At \mbox{$K=35$}, All-F-LMMSE improves on fixed-\mbox{$K$}/D-LMMSE by 24.0\%. ICI-aware optimization lowers OFDM's mean MSE by 78.6--91.1\% relative to the diagonal-gain design. All-F-LMMSE achieves 88.7--95.5\% lower MSE across all seven device counts, with paired 95\% intervals excluding zero. OFDM accounts for leakage in coefficient optimization but retains subcarrier-wise reception, while AFDM combines all received rows. Therefore, this comparison reflects the considered AFDM- and OFDM-AirComp designs rather than an intrinsic waveform ranking.\looseness=-1\par
		
		Figure~\ref{fig:waveform_comparison}(b) uses one MATLAB R2024b computational thread on an AMD Ryzen~9 7940HX to measure transceiver design time given the available CSI. Times are medians of five channel-wise medians, each from three warmed-up repetitions with rotating method order. The interval includes initialization and transmit/receive design, excluding channel generation, waveform-channel formation, CSI acquisition, and data application. All-F-LMMSE takes 4.6--5.4 times S1's time; the tested S3 design takes 25.0--31.1 times All-F-LMMSE's and 7.6--10.4 times AFDM-PC3's. The scalar OTFS design uses fewer receive parameters, whereas the matrix design incurs initialization and repeated transmit/receive updates; All-F-LMMSE constructs its receiver through a shared covariance factorization. These are finite-budget implementation timings.\looseness=-1\par
		
		The joint-configuration experiment below compares fixed AFDM, AFDM-PC3, the adaptive design, ICI-aware OFDM, and the same OTFS algorithms under one transceiver design-time protocol and a sweep of the original matrix-update budget. Dense precoding can absorb a unitary basis change under the common CP and useful-energy constraint, whereas the calibrated AFDM transmitters retain one coefficient per active input.\looseness=-1\par}

	{\subsection{Joint configuration accuracy and transceiver design time}\label{subsec:config_results}
		The joint design fixes \mbox{$N=128$} and \mbox{$M=26$}. The prespecified chirp codebook is \mbox{$M_1\in\{0,1,11,17\}$}: it includes the Fourier limit, the nominal guarded chirp \mbox{$M_1=11$}, and two nonzero chirps below and above the nominal value. The six layouts are \mbox{$\{5j\}$}, \mbox{$\{\lfloor128j/26\rfloor\}$}, \mbox{$\{(3j)_{128}\}$}, \mbox{$\{(7j)_{128}\}$}, \mbox{$\{(11j)_{128}\}$}, and \mbox{$\{j\}$} for \mbox{$j=0,\ldots,25$}, each sorted by index. The nominal chirp is evaluated first, followed by the remaining chirps in ascending order; each chirp uses the six layouts in the listed order. This gives 24 candidates, with the fixed design first. The selection uses calibrated channel statistics and \mbox{$J_{\rm ctr}$}; the perfect-CSI MSE follows~\eqref{eq:joint_lmmse}. The nominal guard conditions in Section~II concern the fixed configuration; this codebook is evaluated with the full fractional-Doppler kernel. A common configuration index takes five uncoded bits, in addition to the existing device shifts and coefficients.
		
		Table~\ref{tab:joint_config_results} isolates chirp and layout adaptation on 300 independent test channels. Chirp-only selection fixes the original layout; layout-only selection fixes \mbox{$M_1=11$}. Both minimize the joint selector's center score and use full-observation LMMSE reception. Joint selection improves on either restriction at all five settings; all 15 joint-versus-other paired differences have negative Bonferroni-adjusted 95\% normal-approximation intervals. At \mbox{$K=35$} and 20~dB, full-MSE codebook enumeration gives a 49.0\% reduction, versus 47.5\% for the center score. At 20~dB, \mbox{$M_1=0$} is selected on 55.0\%/56.7\% of the \mbox{$K=35/85$} channels, whereas nonzero chirps are preferred in the remaining cases, confirming that the favorable chirp configuration is channel dependent rather than universally fixed.\looseness=-1\par
		
		\begin{table}[t]
			{\centering\small
				\caption{{Mean-MSE reduction (\%) relative to fixed AFDM with full-observation reception for the same-score configuration ablation (300 channels).}}
				\label{tab:joint_config_results}
				\setlength{\tabcolsep}{4pt}\renewcommand{\arraystretch}{1.02}
				\begin{tabular}{@{}lrrr@{}}
					\toprule
					\mbox{$K$} / SNR (dB) & Chirp only & Layout only & Joint\\
					\midrule
					35 / 0 & 2.2 & 2.3 & 3.7\\
					35 / 10 & 13.5 & 11.1 & 19.6\\
					35 / 20 & 39.2 & 22.5 & 47.5\\
					5 / 20 & 41.9 & 39.8 & 48.5\\
					85 / 20 & 30.8 & 13.9 & 39.1\\
					\bottomrule
			\end{tabular}}
		\end{table}
		
		\begin{figure*}[t]
			\centering
			\includegraphics[width=0.82\textwidth]{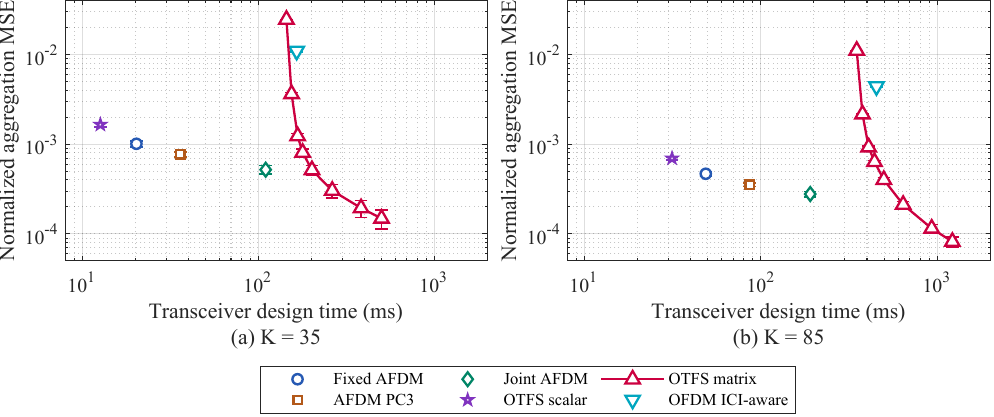}
			\caption{{Transceiver design-time comparison at reference SNR 20~dB for (a) \mbox{$K=35$} and (b) \mbox{$K=85$}. MSE means and pointwise 95\% intervals use 100 paired channels. The OTFS matrix curve follows the original updates of~\cite{XHuang}, from initialization through 30 updates. Timings include waveform-channel preparation and transmit/receive construction, with ICI-aware OFDM using subcarrier-wise reception.}}
			\label{fig:joint_tradeoff}
		\end{figure*}
		
		Figure~\ref{fig:joint_tradeoff} compares all methods on 100 paired nominal-profile, perfect-CSI channels. The unchanged OTFS matrix algorithm~\cite{XHuang} uses budgets \mbox{$0,1,2,3,5,10,20,30$}, each with the same SVD initialization. MSE expectations are analytic. Timings use one MATLAB R2024b computational thread on the same processor, five other channels, and three warmed-up repetitions in rotating order, reporting medians over 15 runs. The timing starts with physical paths or their common time-domain channel and fixed transforms available. All timings include waveform-channel formation, candidate scoring where needed, calibration or optimization, and receiver construction; channel generation, CSI acquisition, post-design error evaluation, and data application are excluded. This interval is broader than that of Fig.~\ref{fig:waveform_comparison}.\looseness=-1\par
		
		At $K=35/85$, joint selection gives MSEs $5.202\times10^{-4}$/$2.784\times10^{-4}$ and median transceiver design times of 110.20/190.60~ms. The corresponding full-matrix implementation takes 202.50/414.61~ms, so exact structural evaluation lowers transceiver design time by 45.6\%/54.0\%. Among the tested budgets, the fastest OTFS matrix points with no larger sample-mean MSE take 1.83/3.36 times the joint transceiver design time. The scalar OTFS design remains faster and less accurate, while longer matrix-design runs attain lower error. Fixed AFDM and AFDM-PC3 require less transceiver design time than joint selection. Joint selection also has lower MSE than the ICI-aware OFDM adaptation at both device counts.\looseness=-1\par
		
		\subsection{Real-source analog and digital mapping comparisons}\label{subsec:digital_comparison}
		To compare analog and digital aggregation of the same numerical task, each device holds \mbox{$M=26$} independent real values uniformly distributed on \mbox{$[-1,1]$}. The desired output is their unquantized sum, and the normalized MSE includes all \mbox{$K=35$} devices. Each method occupies 78 complex dimensions in a block of 128 useful samples plus a 10-sample prefix. The expected transmit-energy ceiling is one per device \emph{including the prefix}. We retain \mbox{$\mathrm{SNR}_{\rm ref}=10\log_{10}(1/(128N_0))$} as the reference convention. This task uses a separate mapping and energy allocation from the QPSK experiment.

		\begin{figure*}[!t]
			\centering
			\includegraphics[width=0.9\textwidth]{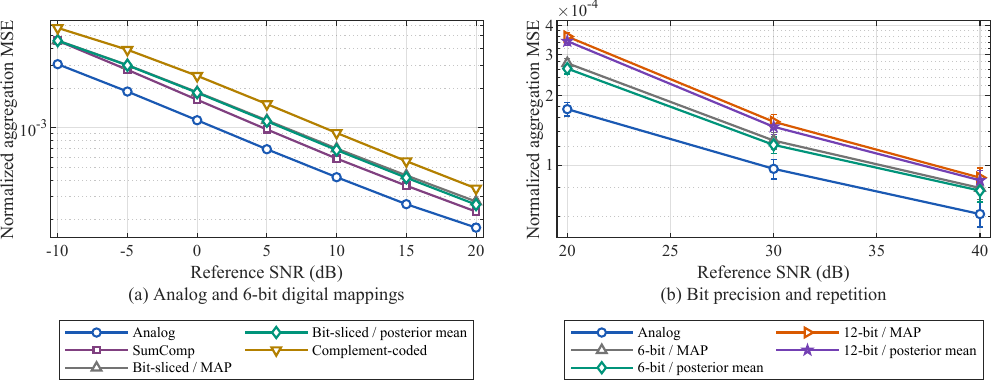}
			\caption{Real-source comparisons with 78 occupied complex dimensions and a common total-energy ceiling: (a) analog and 6-bit digital mappings; (b) the bit-precision/repetition tradeoff. Each point averages 1000 channels and 10 blocks per channel; error bars show channel-based 95\% normal-approximation intervals.
			}
			\label{fig:digital_comparison}
			
		\end{figure*}
		
		\Rtwo{All mappings use $M_1=11$, $c_1=11/256$, and $c_2=1/256$. The 78 occupied DAFT indices after channel compensation are $\mathcal S=\{0,1,\ldots,77\}$. Let $\mathbf E_{\mathcal S}=[\mathbf e_0,\ldots,\mathbf e_{77}]$ and let $\mathbf d_k\in\mathbb C^{78}$ contain the mapped symbols after repetition. For each device $k$, let $\mathbf T_k=\sum_{i=1}^{P_k}h_{k,i}\mathbf T_{k,i}$ be its time-domain channel. The pre-equalizer $\mathbf U_k$ and the useful block $\mathbf s_k$ of each participating device satisfy
			\[
			\mathbf T_k\mathbf U_k=\boldsymbol\Phi^H\mathbf E_{\mathcal S},
			\qquad \mathbf s_k=g\mathbf U_k\mathbf d_k,
			\]
			where $g$ is the common transmit gain.} A data-independent threshold on pre-equalization energy cost selects participating devices, and \Rtwo{we choose $g$ to minimize the predicted sum MSE.} With \mbox{$K_{\rm a}$} participating devices, the objective includes the inactive-device variance \mbox{$(K-K_{\rm a})/3$}. We exclude a device from transmission if \Rtwo{$\|\mathbf T_k\mathbf U_k-\boldsymbol\Phi^H\mathbf E_{\mathcal S}\|_{\rm F}/\sqrt{78}>10^{-7}$}, but retain it in the target sum. Expected energy uses the complete encoded-vector second moment, including repetition correlations and the prefix.\looseness=-1\par

		\begin{table}[t]
			\centering\small
			\caption{Mappings of 26 real values into 78 complex dimensions. Both MAP and posterior-mean variants use the listed bit-sliced mapping.
			}
			\label{tab:digital_resources}
			\renewcommand{\arraystretch}{1.15}
			\begin{tabular}{@{}l c c@{}}
				\toprule
				Mapping & Symbols & Repetitions\\
				\midrule
				Analog pairing & 13 & 6\\
				SumComp, 6-bit / 64-QAM & 26 & 3\\
				Bit-sliced, 6-bit & 39 & 2\\
				Complement-coded, 6-bit / 2-PAM & 78 & 1\\
				Bit-sliced, 12-bit & 78 & 1\\
				\bottomrule
			\end{tabular}
			
		\end{table}
		
		Table~\ref{tab:digital_resources} gives the allocations. Analog pairs two real values per complex symbol and uses LMMSE combining. SumComp~\cite{SRazavikia2} maps 6-bit quantizer indices to 64-QAM integer-ring symbols and decodes by nearest-point decisions on the finite sum lattice. Bit slicing~\cite{JLiu} uses 2-bit slices and a convolved-sum prior for MAP decoding, with \mbox{$3K_{\rm a}+1$} states per slice. Its posterior-mean variant shares the mapping, power allocation, and participation rule. Complement coding~\cite{Wang2026ComplementCoded} uses six 2-PAM components with weights \mbox{$(1,2,4,8,16,-32)$} and linear-MMSE aggregation. Quantizer steps are \mbox{$1/32$} and \mbox{$1/2048$} for 6 and 12 bits. MSE includes quantization, noise, and inactive-device errors.\looseness=-1\par

		For a fixed participating set and precomputed sum prior, SumComp makes two aggregate-lattice coordinate decisions per input. Bit-sliced MAP and posterior-mean decoding evaluate $(3K_{\rm a}+1)$ likelihoods per 2-bit slice. The analog and complement-coded references use linear combining of their assigned components. Shared compensation and participation costs are excluded.
		\looseness=-1\par

		At 20~dB in Fig.~\ref{fig:digital_comparison}(a), analog, SumComp, 6-bit MAP, posterior-mean decoding, and complement coding give MSEs $1.7462\times10^{-4}$, $2.3112\times10^{-4}$, $2.7571\times10^{-4}$, $2.6129\times10^{-4}$, and $3.4679\times10^{-4}$. Figure~\ref{fig:digital_comparison}(b) extends to 40~dB: 12-bit precision does not compensate for reduced repetition relative to 6-bit mapping. Analog has the lowest MSE in this tested uncoded, common-compensation setting; source coding and different compensation designs can change this tradeoff.\looseness=-1\par}

	{\section{{Conclusion}}\label{sec:conclusion}
		{This work develops aggregation-oriented joint chirp and transmit-layout selection for a calibrated AFDM--AirComp transmitter. A center-row error bound selects the configuration, and a path-envelope stopping condition preserves calibration peaks and candidate scores while reducing channel evaluations. The exact channel and covariance model supports sum-estimability and combiner-error analysis, while one full-observation covariance factorization estimates all targets. With accurate CSI, same-criterion ablations show gains from both chirp and layout adaptation. \Rtwo{Joint selection achieves lower MSE than scalar OTFS aggregation and requires less transceiver design time than the tested OTFS matrix designs that attain comparable or lower MSE.} The scalar scheme, fixed AFDM, and its coefficient refinement retain shorter transceiver design time. Fourier-limit selections attribute the gain to adaptive aggregation across configurations. }\looseness=-1\par}
	
	\appendices
	{\section{{Proof of Lemma~\ref{lem:blue-setup}}} \label{A1}
		{Conditioning on \mbox{$\mathcal F$} fixes the channel and combiner. Equation~\eqref{eq:conditional_disturbance} gives \mbox{$\mathbb E[\widehat s\mid\mathbf v[p],\mathcal F]=\mathbf g^H\mathbf H_p\mathbf v[p]$}, which equals \mbox{$\mathbf1^H\mathbf v[p]$} for every target vector iff \mbox{$\mathbf H_p^H\mathbf g=\mathbf1$}. The same equation gives \mbox{$\operatorname{Var}(\widehat s\mid\mathbf v[p],\mathcal F)=\mathbf g^H\mathbf C_p\mathbf g$}, proving~\eqref{g_H_C_p_g}.}
		
		\section{{Proof of Proposition~\ref{prop:blue}}} \label{A2}
		{Set \mbox{$\boldsymbol\omega=\mathbf L^H\mathbf g$}. Then \mbox{$\mathbf g^H\mathbf C_p\mathbf g=\|\boldsymbol\omega\|_2^2$} and \mbox{$\mathbf H_p^H\mathbf g=\mathbf H_w^H\boldsymbol\omega$}.} {Invertible whitening and the Gram factorization give
			\mbox{$\mathcal R(\mathbf H_p^H)=\mathcal R(\mathbf H_w^H)=\mathcal R(\mathbf G)$}.
			Under the stated estimability condition, \mbox{$\mathbf G\mathbf G^\dagger\mathbf1=\mathbf1$}. Thus \mbox{$\boldsymbol\omega_0=\mathbf H_w\mathbf G^\dagger\mathbf1$} is feasible. Every other feasible vector is \mbox{$\boldsymbol\omega_0+\mathbf d$}, with \mbox{$\mathbf H_w^H\mathbf d=\mathbf0$}. Since \mbox{$\boldsymbol\omega_0\in\mathcal R(\mathbf H_w)$}, these vectors are orthogonal and
			\mbox{$\|\boldsymbol\omega_0+\mathbf d\|_2^2=\|\boldsymbol\omega_0\|_2^2+\|\mathbf d\|_2^2$}.
			The unique minimum occurs at \mbox{$\mathbf d=\mathbf0$}, yielding~\eqref{eq:blue-solution}. Substitution of the compact SVD gives~\eqref{eq:blu_svd}. The same proof with \mbox{$\mathbf D_p$} in place of \mbox{$\mathbf C_p$} gives~\eqref{eq:diagonal_pseudoinverse} for the diagonal design objective.}
		
		\section{{Proof of Lemma~\ref{lem:blu-consistency}}} \label{L2}
		{Feasibility gives \mbox{$\mathbf H_p^H\mathbf g_{\rm BLU}=\mathbf G\mathbf G^\dagger\mathbf1=\mathbf1$}, proving~\eqref{eq:blu_unbiased_final}. Whitening and \mbox{$\mathbf G^\dagger\mathbf G\mathbf G^\dagger=\mathbf G^\dagger$} give \mbox{$\mathbf g_{\rm BLU}^H\mathbf C_p\mathbf g_{\rm BLU}=\mathbf1^H\mathbf G^\dagger\mathbf1$}. The bound $\mathbf G^\dagger\preceq\mathbf V_{r_H}\mathbf V_{r_H}^H/\lambda_{\min}^{+}(\mathbf G)$ and $\|\mathbf1\|_2^2=K$ prove~\eqref{eq:blu_nmse_upper_simple}. Under~\eqref{eq:sum_anchor}, the feasible single-row combiner gives the upper bound~\eqref{eq:blu_anchor_bound}.}
		
		\section{{Proof of Proposition~\ref{prop:lmmse}}} \label{A3}
		{For $\widehat s=\boldsymbol\omega^H\mathbf y_w$, the observation covariance is $\mathbf R_w=\sigma_v^2\mathbf H_w\mathbf H_w^H+\mathbf I\succ0$ and its cross covariance with the sum is $\mathbf r_{ws}=\sigma_v^2\mathbf H_w\mathbf1$. Quadratic minimization gives $\boldsymbol\omega_{\rm L}=\mathbf R_w^{-1}\mathbf r_{ws}$. With $\lambda=1/\sigma_v^2$, the identity
			\[
			(\mathbf H_w\mathbf H_w^H+\lambda\mathbf I)^{-1}\mathbf H_w
			=\mathbf H_w(\mathbf G+\lambda\mathbf I)^{-1}
			\]
			and \mbox{$\mathbf g=\mathbf L^{-H}\boldsymbol\omega$} yield~\eqref{eq:lmmse-w}--\eqref{eq:lmmse-g}, including rank-deficient channels.}
		
		\section{{Proof of Lemma~\ref{lem:lmmse-mse}}} \label{L3}
		{For \mbox{$\boldsymbol\omega=\mathbf H_w\mathbf w$}, the target and disturbance cross term vanishes, and~\eqref{eq:actual_combiner_mse} becomes
			\[
			J_{\rm sum}(\mathbf w)=\sigma_v^2\|\mathbf1-\mathbf G\mathbf w\|_2^2
			+\mathbf w^H\mathbf G\mathbf w.
			\]}{For \mbox{$\mathbf w_{\rm L}=(\mathbf G+\lambda\mathbf I)^{-1}\mathbf1$}, we have \mbox{$\mathbf1-\mathbf G\mathbf w_{\rm L}=\lambda\mathbf w_{\rm L}$}} {and \mbox{$\sigma_v^2\lambda=1$}. Hence
			\[
			J_{\rm sum}(\mathbf w_{\rm L}) =\mathbf w_{\rm L}^H(\mathbf G+\lambda\mathbf I)\mathbf w_{\rm L}=\mathbf1^H(\mathbf G+\lambda\mathbf I)^{-1}\mathbf1.
			\]If \mbox{$\mathbf1\in\mathcal R(\mathbf G)$}, let \mbox{$d_j>0$} and \mbox{$\mathbf q_j$} denote its positive eigenvalues and corresponding orthonormal eigenvectors. The difference of the source-averaged MSEs is
			\[
			\begin{aligned}
				\mathrm{MSE}_{\rm BLU}-\mathrm{MSE}_{\rm L}
				&=\sum_{j=1}^{r_H}|\mathbf q_j^H\mathbf1|^2
				\left(\frac{1}{d_j}-\frac{1}{d_j+\lambda}\right)>0.
			\end{aligned}
			\]
			At least one coefficient is nonzero because \mbox{$\mathbf1\ne\mathbf0$} belongs to the positive-eigenvalue subspace. This proves~\eqref{eq:lmmse_tightens_blu_mse} and the stated limit for fixed \mbox{$\mathbf G$}. If the sum is not estimable, its component in \mbox{$\mathcal N(\mathbf G)$} contributes \mbox{$\|\mathbf P_{\mathcal N(\mathbf G)}\mathbf1\|_2^2/\lambda$} to~\eqref{eq:lmmse_mse_closed}, where \mbox{$\mathbf P_{\mathcal N(\mathbf G)}$} is the orthogonal projector onto the null space.
			
			The error of an arbitrary fixed combiner is \mbox{$\widehat s-s[p]=-\mathbf b^H\mathbf v[p]+\mathbf g^H\mathbf n_p$}, with \mbox{$\mathbf b=\mathbf1-\mathbf H_p^H\mathbf g$}. Expanding its squared magnitude and using zero target--disturbance cross-covariance proves~\eqref{eq:actual_combiner_mse}. Substituting~\eqref{eq:design_combiner} and \mbox{$\mathbf H_p^H\mathbf L_D^{-H}\mathbf H_D=\mathbf G_D$} gives~\eqref{eq:regularization_bias}. The truncated-SVD combiner satisfies \mbox{$\mathbf H_p^H\mathbf g=\mathbf V_\vartheta\mathbf V_\vartheta^H\mathbf1$}, which gives~\eqref{eq:numerical_estimability} and its target residual. Finally,
			\mbox{$\kappa_2(\mathbf G_D+\theta\mathbf I) =\frac{d_{\max}+\theta}{d_{\min}+\theta}$}, \mbox{$\theta>0$},
			so solving the inequality \mbox{$\kappa_2\le\kappa_\star$} for \mbox{$\theta$} yields~\eqref{eq:condition_loading}.}}

\end{document}